%% file: main_arxiv.tex
\documentclass[a4paper,10pt,twocolumn]{article}

\usepackage[T1]{fontenc}
\usepackage{arxiv}
\usepackage[numbers,sort&compress]{natbib}
\input{packages}

\hypersetup{
  pdftitle={Topology Optimization of Air-Cooled Heat Sinks: Design Strategies, Numerical Simulation, and Experimental Validation},
  pdfauthor={Serouj Djabraian, Fabian Teichmann, Sebastian Müller},
  pdfkeywords={Topology optimization, Heat sink, Air cooling, Conjugate heat transfer, Maximum length-scale constraint, Pin fin, Investment casting}
}

\title{Topology Optimization of Air-Cooled Heat Sinks: Design Strategies, Numerical Simulation, and Experimental Validation}

\addauthor*{Serouj Djabraian}{0009-0002-2093-1243}
\addauthor{Fabian Teichmann}{0000-0001-9353-9168}
\addauthor{Sebastian Müller}{0000-0001-8693-6341}
\corremail{serouj.d.djabraian@fau.de}

\addaffil{Friedrich-Alexander-Universität Erlangen-Nürnberg, Chair of Casting Technology, Dr.-Mack-Straße 81, Fürth, 90762, Germany}

\preprintnote{A Preprint}

\begin{document}

\maketitlewithabstract
  {\input{abstract}}
  {Topology optimization, Heat sink, Air cooling, Conjugate heat transfer, Maximum length-scale constraint, Pin fin, Investment casting}

\input{content}

\end{document}

%% file: packages.tex
\usepackage{amssymb}
\usepackage{amsmath}
\usepackage{subcaption}
\usepackage{booktabs}
\usepackage{multirow}
\usepackage{array}
\usepackage{siunitx}
\usepackage{tikz}
\usetikzlibrary{patterns,decorations.pathmorphing}
\usepackage{pgfplots}
\pgfplotsset{compat=1.18}
\input{fau_colors}

\usepackage{hyperref}
\hypersetup{colorlinks=true, linkcolor=blue, citecolor=blue, filecolor=blue, urlcolor=blue}
\usepackage[capitalise,noabbrev]{cleveref}
\usepackage{xurl}

\newlength{\meshh}

%% file: fau_colors.tex
\definecolor{faublau}{RGB}{4,49,106}
\definecolor{faudunkelblau}{RGB}{4,30,66}
\definecolor{philgelb}{RGB}{253,183,53}
\definecolor{philorange}{RGB}{232,119,34}
\definecolor{rwrot}{RGB}{197,15,60}
\definecolor{rwdunkelrot}{RGB}{151,27,47}
\definecolor{medblau}{RGB}{24,180,241}
\definecolor{meddunkelblau}{RGB}{0,82,135}
\definecolor{natgrün}{RGB}{123,183,37}
\definecolor{natdunkelgrün}{RGB}{38,97,65}
\definecolor{tfmetallic}{RGB}{140,159,177}
\definecolor{tfdunkelmetallic}{RGB}{47,88,110}
\definecolor{schwarz}{RGB}{0,0,0}

\definecolor{faublau062}{RGB}{97,125,161}
\definecolor{faublau037}{RGB}{160,177,198}
\definecolor{faublau025}{RGB}{192,203,218}
\definecolor{faublau012}{RGB}{211,220,242}

\definecolor{faudunkelblau062}{RGB}{97,113,136}
\definecolor{faudunkelblau037}{RGB}{160,169,183}
\definecolor{faudunkelblau025}{RGB}{192,205,208}
\definecolor{faudunkelblau012}{RGB}{223,226,241}

\definecolor{philgelb062}{RGB}{254,206,118}
\definecolor{philgelb037}{RGB}{254,228,178}
\definecolor{philgelb025}{RGB}{254,237,204}
\definecolor{philgelb012}{RGB}{255,245,224}

\definecolor{philorange062}{RGB}{239,163,105}
\definecolor{philorange037}{RGB}{246,203,171}
\definecolor{philorange025}{RGB}{249,221,200}
\definecolor{philorange012}{RGB}{252,237,226}

\definecolor{rwrot062}{RGB}{221,115,124}
\definecolor{rwrot037}{RGB}{235,171,174}
\definecolor{rwrot025}{RGB}{241,200,201}
\definecolor{rwrot012}{RGB}{252,220,227}

\definecolor{rwdunkelrot062}{RGB}{190,113,125}
\definecolor{rwdunkelrot037}{RGB}{216,167,198}
\definecolor{rwdunkelrot025}{RGB}{230,198,205}
\definecolor{rwdunkelrot012}{RGB}{244,226,229}

\definecolor{medblau062}{RGB}{109,208,246}
\definecolor{medblau037}{RGB}{167,236,250}
\definecolor{medblau025}{RGB}{197,236,251}
\definecolor{medblau012}{RGB}{227,250,255}

\definecolor{meddunkelblau062}{RGB}{90,164,179}
\definecolor{meddunkelblau037}{RGB}{158,189,209}
\definecolor{meddunkelblau025}{RGB}{191,218,245}
\definecolor{meddunkelblau012}{RGB}{222,241,252}

\definecolor{natgrün062}{RGB}{172,210,117}
\definecolor{natgrün037}{RGB}{205,228,172}
\definecolor{natgrün025}{RGB}{222,237,200}
\definecolor{natgrün012}{RGB}{232,252,220}

\definecolor{natdunkelgrün062}{RGB}{118,155,135}
\definecolor{natdunkelgrün037}{RGB}{172,195,174}
\definecolor{natdunkelgrün025}{RGB}{201,215,207}
\definecolor{natdunkelgrün012}{RGB}{222,235,220}

\definecolor{tfmetallic062}{RGB}{182,194,206}
\definecolor{tfmetallic037}{RGB}{211,218,225}
\definecolor{tfmetallic025}{RGB}{235,240,247}
\definecolor{tfmetallic012}{RGB}{243,245,247}

\definecolor{tfdunkelmetallic062}{RGB}{124,150,163}
\definecolor{tfdunkelmetallic037}{RGB}{176,191,200}
\definecolor{tfdunkelmetallic025}{RGB}{228,233,236}
\definecolor{tfdunkelmetallic012}{RGB}{229,233,236}

\definecolor{schwarz062}{RGB}{94,94,94}
\definecolor{schwarz037}{RGB}{158,158,158}
\definecolor{schwarz025}{RGB}{191,191,191}
\definecolor{schwarz012}{RGB}{222,222,222}

\colorlet{col1}{faublau}           
\colorlet{col2}{tfdunkelmetallic}  
\colorlet{col3}{rwrot}             
\colorlet{col4}{natgrün}           
\colorlet{col5}{philgelb}          
\colorlet{col6}{philorange}        
\colorlet{col7}{rwdunkelrot}       
\colorlet{col8}{natdunkelgrün}     
\colorlet{col9}{medblau}           
\colorlet{col10}{meddunkelblau}    
\colorlet{col11}{tfmetallic}       
\colorlet{col12}{faudunkelblau}    
\colorlet{col13}{philgelb062}      
\colorlet{col14}{tfdunkelmetallic012} 
\colorlet{col15}{schwarz}          

%% file: abstract.tex
Topology optimization (TO) based on heat conduction alone avoids resolving the flow during the optimization and is therefore much cheaper than fully coupled formulations, but it tends to produce bulky designs with little wetted surface area. This study investigates how conduction-based TO performs under forced air convection compared with conventional plate fin and pin fin heat sinks. Six TO designs were obtained in 2D and 3D from three formulations: pure heat conduction, pure heat conduction with a maximum length-scale constraint, including a new anisotropic constraint for 3D designs, and heat conduction with a uniform convective sink. These designs and eight benchmark heat sinks of the same target solid volume fraction were evaluated with conjugate heat transfer (CHT) simulations, and eight heat sinks were investment cast from AlSi12 and tested in a wind tunnel. The measured and simulated thermal resistances deviate by \SI{6.8}{\percent} on average, which is of the same order as the experimental uncertainty, and the experiments reproduce the ranking of the designs. Without the length-scale constraint, the TO designs are outperformed by the benchmarks. With the constraint, both the 2D and the 3D design lie on the Pareto front of the investigated designs in terms of thermal resistance and pressure drop, and the 3D design reduces the pressure drop of the unconstrained design by \SI{39}{\percent} at almost the same thermal resistance and with \SI{26}{\percent} less material. A maximum length-scale constraint therefore makes conduction-based TO competitive with conventional heat sinks under forced convection.

%% file: content.tex
\input{nomenclature}

\section{Introduction}
\label{sec:introduction}

Rising energy consumption and increasingly compact high-power equipment are placing growing thermal management demands across computing, power electronics, and mechanical systems. This trend is illustrated by the growth of global data center electricity demand, which increased by \SI{17}{\percent} in 2025 alone, compared with a \SI{3}{\percent} growth rate for overall global electricity demand, and is projected to double by 2030, with electricity consumption from data centers focused on artificial intelligence (AI) alone surging by \SI{50}{\percent} in 2025 and expected to triple over the same period~\cite{IEA2026}. In the automotive sector, wide bandgap silicon carbide semiconductors, now used in roughly half of newly launched battery electric vehicle models, are enabling traction inverters with higher power density, and a recent review across the industry identifies thermal management as an emerging bottleneck for further power density gains, driven by rising switching frequencies and current densities~\cite{Sachs2025}. A 2024 roadmap from the U.S. Department of Energy for automotive power electronics reports a power density of \SI{30}{\kilo\watt\per\liter} for inverters found in vehicles on the road today, with a target of \SI{225}{\kilo\watt\per\liter} by 2035~\cite{USDrive2024}. A comparable trend appears in computing hardware. An analysis of 16 years of publicly submitted server processor benchmark data, published in 2024, shows that power consumption at full load has increased by a factor of roughly 2.5 for processors released since 2022 compared with those released before 2010, and that air cooling is expected to become infeasible above roughly \SI{400}{\watt} of thermal design power~\cite{Tropgen2024}. Graphics processing units (GPUs) follow the same pattern. An analysis of 102 NVIDIA datacenter GPUs released between 2007 and 2025 finds that the thermal design power of the top-performing GPU released each year grew at a compound annual rate of \SI{8.6}{\percent}, from \SI{170.9}{\watt} in 2007 to \SI{1100}{\watt} in 2025~\cite{DelSozzo2026}.

Forced convection cooling remains the dominant thermal management strategy for the much larger population of power electronics and computing hardware. As power densities continue to rise, the removal of heat to the surrounding coolant has become a primary design constraint for these devices. Heat sinks remain the most common solution. A thermally conductive structure is attached to the heat source, increasing the surface area available for heat transfer to the coolant. In forced convection cooling, the wetted surface area in contact with the coolant is a key driver of thermal performance, but it must be balanced against other performance metrics of the heat sink. Conventional heat sinks rely on simple, regularly arranged fin geometries such as straight plate fins, pin fin arrays of various cross sections, and flared fins. These designs are described by a number of geometric parameters, typically fin thickness or pin diameter, pitch, fin count, height, and array length, and their thermal performance has been studied extensively for various cases. Because of this, optimizing a conventional geometry is a parametric problem. The design space is explored by varying these parameters and evaluating each candidate, for example through its thermal or hydraulic performance. Lange~et~al.~\cite{Lange2018} required six independent geometric parameters to describe a single fin array in an optimization study, showing that even a relatively simple fin geometry already involves a significant number of design variables. As the geometry becomes more complex, the number of parameters needed to describe it also grows. Ge~et~al.~\cite{Ge2022} characterized a mini channel heat sink with nonuniform fins in a staggered arrangement using up to ten geometric design variables, including fin lengths and longitudinal spacings, and required a genetic algorithm with multiple objectives, combined with computational fluid dynamics (CFD) simulations, to search this large design space. Fu~et~al.~\cite{Fu2025} selected five independent geometric parameters to describe a microchannel pin fin hybrid heat sink and required the combined use of the Taguchi method, response surface modeling, and the non-dominated sorting genetic algorithm (NSGA-II) to navigate this design space. These approaches can identify improved designs within the chosen parametric family, but they remain limited to the geometric topology chosen at the very beginning. In other words, the designer must decide the general shape of the solution before the optimization even begins. As the number of parameters and the complexity of the geometry increase, the computational effort needed to evaluate many candidates using CFD also grows quickly, and the topology fixed at the start remains a hard limit on what can be achieved. Each design candidate is typically evaluated using conjugate heat transfer (CHT) simulations, which couple the fluid flow equations to the solid heat conduction equation through temperature and heat flux continuity at the interface. Physics-informed neural networks (PINNs) have recently been proposed as surrogate models for heat transfer problems~\cite{Lee2025,Hashemi2024}, but both CHT and PINN-based methods carry a significant computational cost and depend on the choice of turbulence model, boundary conditions, and mesh resolution. When many design candidates must be evaluated, the total computational effort needed for parametric heat sink optimization can therefore become substantial.

Topology optimization (TO) offers a fundamentally different approach. Instead of varying the parameters of a fixed geometry, TO determines the distribution of material within a design domain that minimizes a chosen objective, subject to a set of constraints. The resulting geometry is not decided in advance and can take forms that are not intuitive to a human designer, which gives TO more design freedom than a parametric approach. The solid isotropic material with penalization method (SIMP)~\cite{Bendsoe1999} is the most widely used density-based formulation for TO. It has been applied to many conduction heat transfer problems~\cite{Gersborg2006,Iga2009}, including the design of cooling structures for industrial applications such as die casting molds~\cite{Djabraian2024}, where TO cooling structures were shown to outperform conventional drilled cooling channels in both thermal dissipation and temperature uniformity.

Two broad strategies have emerged in the literature for problems that involve fluid flow. The first strategy solves the full coupled fluid and thermal problem inside the optimization loop, using a Brinkman penalization to suppress the velocity field in solid regions. This fully coupled approach has been demonstrated for both natural convection~\cite{Alexandersen2018,Lazarov2018} and forced convection~\cite{Dilgen2018,Rogi2023,Sun2024}, with experimental validation on prototypes made using additive manufacturing. Rogié and Andreasen~\cite{Rogi2023} showed that fully three-dimensional (3D) formulations can reduce chip temperature rise by up to \SI{70}{\percent} compared with industry-standard microchannel designs, and found that in forced convection, thin features and small channels are generally beneficial because they increase the available wetted area. Sun~et~al.~\cite{Sun2024} recently reported an experimental validation of fully 3D TO heat sinks for forced convection, manufactured using laser powder bed fusion and tested under forced liquid cooling. The second strategy avoids resolving the fluid flow during the optimization altogether. Instead, it treats the problem as pure conduction, sometimes with a convective surface coefficient that depends on the design~\cite{Dede2009,Dede2015}. This conduction-only formulation is much cheaper to compute and remains attractive when the design domain is large, when data on the fluid flow are uncertain, or when the optimization must be repeated for many configurations. It carries a known limitation, however, since the resulting designs tend to feature thick and bulky solid members. These members minimize the internal thermal resistance but leave much of the available wetted surface area unused.

This trade-off motivates the present study. The literature contains a growing body of work on fully coupled TO for fluid flow, but comparatively few studies have examined how a conduction-only formulation can be modified to perform well under forced convection without resolving the flow during the optimization. One natural way to address this is to impose a maximum length-scale constraint, which limits the local thickness of solid members and promotes thinner features with more surface area. Such constraints have been proposed for porous infill design in two dimensions~\cite{Dou2020} and for the suppression of bulky members in structural TO~\cite{Lazarov2017}, but their extension to 3D heat sinks for forced convection remains uninvestigated. A simpler alternative is to approximate the convective heat removal by a uniform, density-independent sink term, which accounts for convection throughout the design domain without resolving the flow. Furthermore, two-dimensional (2D) formulations remain attractive for extruded heat sinks because of their low computational cost, whereas 3D formulations allow features in all spatial directions, so that the benefit of the additional design freedom under forced convection, and its cost in pressure drop, is of practical interest. Finally, most experimental validations of TO heat sinks rely on additively manufactured metal parts~\cite{Sun2024,Dede2015}. Investment casting from printed patterns avoids metal printing and the removal of support structures from the metal part, and allows the use of established casting alloys, as demonstrated by Lei~et~al.~\cite{Lei2018} for TO heat sinks cast in a tin-based alloy from stereolithography patterns.

This work therefore presents a combined numerical and experimental study that compares TO and conventional heat sinks under forced convection cooling using air. Reference pin fin and plate fin geometries are compared against TO designs obtained from a conduction-only formulation, including a new anisotropic extension of the maximum length-scale constraint developed for 3D geometries. All designs are evaluated using CHT simulations, and a subset of representative geometries is investment cast from the aluminum casting alloy AlSi12, using directly printed wax patterns with a dissolvable support material, and tested in a lab-scale wind tunnel. The study thereby shows to what extent conduction-based TO, combined with suitable constraints, can compete with conventional heat sinks under forced air convection.

\section{Methodology}
\label{sec:methodology}

To investigate the thermal performance of different TO formulations, a numerical investigation is conducted, followed by an experimental validation. First, TO finds the optimal placement of solid material inside the design domain, under various boundary conditions and constraints and for different objective functions. The TO step is conducted in COMSOL Multiphysics 6.3 in both 2D and 3D design domains and exported as .stl files that represent the surfaces of the optimal geometry of the heat sink. A steady-state CHT simulation of each heat sink, using the $k$--$\omega$ shear stress transport (SST) turbulence model, is then conducted in OpenFOAM v13 to analyze its thermal performance. The thermal performance of these TO heat sinks is compared to that of classical plate fin and pin fin heat sinks. Second, heat sink geometries are manufactured in-house by investment casting and tested for their thermal performance experimentally in a lab-scale experimental setup. The experimental method validates the CHT simulations while confirming the thermal performance of each heat sink. 

\subsection{Benchmark geometries}
\label{ssec:benchmark_geometries}

Two main benchmark geometries are chosen as the classical designs commonly found on the market: rectangular plate fins and cylindrical pin fins. Both geometries are created in a cubic design domain of edge length $L=\SI{40}{\mm}$ with the same target solid volume fraction $V_f=0.30$. For each geometry, only the fin count $N\in\{4,5,6,7\}$ is set directly. The fin thickness $t$ or the pin diameter $D$ and the array pitch $p$ are then calculated from $N$ and the target volume fraction according to \cref{eq:rf-sizing,eq:pf-sizing}. Both geometries have a constant fin height $H_\mathrm{fin}=\SI{38}{\mm}$, which corresponds to the height reached by the TO designs of \cref{ssec:topo}, and an edge margin $\delta=\SI{2}{\mm}$ on all sides of the \qtyproduct{40 x 40}{\mm} footprint, which is centered on a \qtyproduct{50 x 50 x 3}{\mm} base plate. All benchmark heat sinks thus have a solid volume of $V_f L^3 = \SI{19200}{\cubic\mm}$ above the base plate.

For the rectangular plate fin geometry (RF-$N$), with extrusion depth $\ell=L-2\delta=\SI{36}{\mm}$ in the flow direction,
\begin{equation}
t(N) = \frac{V_f L^3}{N\,H_\mathrm{fin}\,\ell},
\qquad
p(N) = \frac{L-2\delta-t(N)}{N-1}
\label{eq:rf-sizing}
\end{equation}
For the pin fin arrays (PF-$N$), arranged as an $N\times N$ grid,
\begin{equation}
D(N) = \sqrt{\frac{4\,V_f L^3}{\pi\,H_\mathrm{fin}\,N^2}},
\qquad
p(N) = \frac{L-2\delta-D(N)}{N-1}
\label{eq:pf-sizing}
\end{equation}

The design parameters of both geometries are illustrated in \cref{fig:benchmark_geometries}. These two benchmark heat sinks with various versions each serve as the conventional baseline geometries against which the TO designs of \cref{ssec:topo} are compared. 

\input{Fig1_benchmarks}

\subsection{Topology optimization}
\label{ssec:topo}

TO is conducted under different formulations and constraints. The formulations and the resulting geometries are illustrated in \cref{fig:bc-cases}. The first formulation, pure heat conduction, is also used with an added maximum length-scale constraint in a second case. The second formulation consists of a uniform, density-independent convective sink combined with a prescribed heat flux boundary condition, approximating forced convection without resolving the surrounding fluid flow. Both formulations are implemented in 2D and 3D. The boundary conditions in \cref{fig:bc-cases} are shown in 2D only but the same conditions apply in 3D, with each boundary condition applied on a face rather than an edge. Similar to the benchmark heat sinks, the design domain $\Omega$ has dimensions of \qtyproduct{40 x 40}{\mm} in 2D and \qtyproduct{40 x 40 x 40}{\mm} in 3D, with the same target volume fraction $V_f=0.30$. Like the plate fins, the 2D designs are extruded in the flow direction by $\ell=\SI{36}{\mm}$, with the same solid volume as the 3D designs. All TO designs reach a height of about \SI{38}{\mm} above the base plate. Their geometries are extracted at a density threshold of 0.5, which gives solid volume fractions of 0.29 to 0.30 for all TO designs except TO-3DR. In TO-3DR, intermediate densities remain in the upper part of the design domain, far from the heated face, so that its solid volume fraction is only 0.22. The design domain is discretized with a density variable $\theta\in[0,1]$, which is filtered and projected using the same Helmholtz filter~\cite{Lazarov2011} and hyperbolic tangent projection as in our previous work~\cite{Djabraian2024}, with filter radius $R_{\min}$ and projection slope $\beta$. Steady-state heat conduction is governed by
\begin{equation}
-\nabla\cdot\!\big(k_{\mathrm{SIMP}}\nabla T\big) = Q \quad \text{in } \Omega
\label{eq:governing}
\end{equation}
with the SIMP interpolation between the void and solid thermal conductivities $k_{\min}$ and $k_{\max}$ \cite{Bendsoe1999,Djabraian2024},
\begin{equation}
k_{\mathrm{SIMP}} = (k_{\max}-k_{\min})\,\theta^{\,p_{\mathrm{SIMP}}} + k_{\min}
\label{eq:ksimp}
\end{equation}
with a ratio of $k_{\max}/k_{\min}=10^3$ for all cases. For pure heat conduction, the optimized design depends only on this ratio and not on the absolute conductivities, since scaling $k_{\max}$ and $k_{\min}$ by the same factor only scales the temperature field. All problems are solved with the method of moving asymptotes (MMA)~\cite{Svanberg1987}, as implemented in the \textsc{Optimization} module of COMSOL Multiphysics 6.3. The optimizations were run on 16 cores, and TO-3DR on 32 cores, of the same compute nodes as the CHT simulations described in \cref{ssec:cht}. The projection slope $\beta$ and the penalization factor $p_{\mathrm{SIMP}}$ are advanced together through a four-step continuation, $\beta=1,2,4,8$ and $p_{\mathrm{SIMP}}=1,2,3,4$, with each step started from the solution of the previous step to prevent the solver from becoming trapped in poor local minima. Each continuation step is solved for a maximum of 100 iterations, yielding a maximum of 400 iterations in total per geometry. The Helmholtz filter radius $R_{\min}$ for all cases is set to \SI{1}{\milli\meter}, which enables feasible in-house manufacturing of the heat sinks described in \cref{ssec:manufacturing}. 

\input{Fig2_TOgeometries}

\paragraph{\textbf{Pure heat conduction}} 
The boundary conditions of the classical conduction case are illustrated in \cref{fig:bc-pureconduction}, following the classical TO for heat transfer problems~\cite{Bendsoe2003}, resulting in the TO-2D and TO-3D geometries of \cref{fig:bc-geoms}. A uniform volumetric heat source $Q$ is applied over $\Omega$, with the temperature $T=0$ set at one of its boundaries. The remaining boundaries are adiabatic, and $\theta = 0$ is prescribed on them. The objective function $f_0$ of the optimization problem minimizes the thermal compliance over the design domain $\Omega$, which is analogous to maximizing the thermal conductivity,
\begin{equation}
\min_{\theta}\; f_0 = \int_\Omega k_{\mathrm{SIMP}}\,(\nabla T)^2\,d\Omega,
\quad
\text{s.t.}\; \frac{1}{|\Omega|}\int_\Omega\theta\,d\Omega \le V_f
\label{eq:refobj}
\end{equation}

As depicted in \cref{fig:bc-geoms}, the classical TO approach results in geometries with thick features both in 2D and 3D. Therefore, additional constraints on feature thickness are applied through a maximum length-scale indicator, inspired by the implicit local-volume-control principle of Dou~\cite{Dou2020}, promoting thin, fin-like features over thick blocks of solid material, as seen in the resulting TO-2DR and TO-3DR geometries of \cref{fig:bc-geoms}. In 2D, this is achieved by solving for a scalar auxiliary field $\psi$ via the maximum-length-scale partial differential equation (PDE) filter of \cite{ComsolMLS},
\begin{equation}
-R_{\max}^2\,\nabla^2 \psi + (1-\theta)\,\psi = 1.5\,\theta - 0.5
\; \text{in } \Omega,
\quad \psi = 0.5 \ \text{on } \partial\Omega
\label{eq:mls2d_pde}
\end{equation}
where $R_{\max}=\SI{2}{\mm}$ was set to limit the thickness of the solid material by gating the density field,
\begin{equation}
\theta_{g} = 0.5\,\theta\Big[1-\tanh\!\big(\beta\,(\psi-1)\big)\Big]
\label{eq:thetamod2d}
\end{equation}
where $\theta$ in \cref{eq:ksimp,eq:refobj} is replaced by $\theta_g$.

However, the scalar indicator implemented as a maximum length-scale constraint in 2D does not distinguish material direction and, in 3D, permits plate- or wall-like morphologies, which hamper fluid flow according to the authors' experience. Anisotropic formulations have been proposed in TO, for example an anisotropic Helmholtz filter to impose extrusion constraints~\cite{Wang2020} and a directional maximum length-scale control~\cite{Song2024}. Here, the anisotropy is instead introduced into the maximum length-scale indicator itself. We compute a density-weighted local structure tensor from smoothed moments of $\theta^2$, inspired by the singular-value-based geometric dimensionality control of Gerzen et~al.~\cite{Gerzen2022}, obtained over a kernel radius $R_v=\SI{1.3}{\mm}$ through the same Helmholtz-type PDE operator as the density filter~\cite{Djabraian2024},
\begin{equation}
-R_v^2\nabla^2 p_\alpha + p_\alpha = f_\alpha(\mathbf{x}) \quad \text{in }\Omega,
\qquad \partial p_\alpha/\partial n = 0 \ \text{on }\partial\Omega
\label{eq:mls_moments}
\end{equation}
with source terms $f_0=\theta^2$, $f_{1i}=\theta^2\hat x_i$, $f_{2ij}=\theta^2\hat x_i\hat x_j$, $\hat x_i \equiv x_i/R_v$, and $i,j\in\{x,y,z\}$, for the ten $0^{\text{th}}$-, $1^{\text{st}}$-, and $2^{\text{nd}}$-order moments of $\theta^2$, assembled into the local structure tensor
\begin{equation}
M_{ij} = p_{2ij} - \frac{p_{1i}\,p_{1j}}{p_0^f},
\qquad p_0^f = \max(p_0,\,10^{-4})
\label{eq:covariance}
\end{equation}
whose middle eigenvalue $\lambda_{\mathrm{mid}}$ is used to gate the density where $s_2 \equiv \lambda_{\mathrm{mid}}/2$ exceeds a prescribed cap $s_{2,\mathrm{cap}}=0.15$,
\begin{equation}
\theta_{g} = 0.5\,\theta\Big[1-\tanh\!\big(\beta\,(s_2/s_{2,\mathrm{cap}}-1)\big)\Big]
\label{eq:gate-aniso}
\end{equation}
where $\theta$ in \cref{eq:ksimp,eq:refobj} is replaced by $\theta_g$.

\paragraph{\textbf{Density-independent convection}} 
The boundary conditions are illustrated in \cref{fig:bc-convection}, resulting in the TO-2DC and TO-3DC geometries of \cref{fig:bc-geoms}. A uniform volumetric sink term $h_{\mathrm{vol}}(T-T_\infty)$, independent of $\theta$, is applied throughout $\Omega$ at ambient temperature $T_\infty=\SI{293.15}{\kelvin}$, with a prescribed heat flux $q_{\mathrm{flux}}=\SI{1e4}{\watt\per\square\metre}$ entering through one boundary. All other boundaries are adiabatic, and $\theta = 0$ is prescribed on them,
\begin{equation}
\begin{aligned}
-\nabla\cdot\!\big(k_{\mathrm{SIMP}}\nabla T\big) + h_{\mathrm{vol}}\,(T-T_\infty) &= 0 && \text{in } \Omega\\
k_{\mathrm{SIMP}}\,\partial T/\partial n &= q_{\mathrm{flux}} && \text{on } \Gamma_q
\end{aligned}
\label{eq:case1pde}
\end{equation}
with the corresponding objective
\begin{equation}
\min_{\theta}\; f_0 = \int_{\Gamma_q} q_{\mathrm{flux}}\,(T-T_\infty)\,d\Gamma,
\quad
\text{s.t.}\; \frac{1}{|\Omega|}\int_\Omega\theta\,d\Omega \le V_f
\label{eq:case1obj}
\end{equation}
The sink coefficient $h_{\mathrm{vol}}$ is calibrated from a surface convection coefficient $h_o=\SI{100}{\watt\per\square\metre\per\kelvin}$. In 2D, treating the domain as a plate of thickness $d_z=\SI{1}{\mm}$ with convection on both flat faces gives
\begin{equation}
h_{\mathrm{vol,2D}} = \frac{2h_o}{d_z}
\label{eq:hvol2d}
\end{equation}
The 3D value is calibrated to match the same characteristic thermal decay length,
\begin{equation}
L_c = \sqrt{\frac{k}{h_{\mathrm{vol}}}},
\qquad
h_{\mathrm{vol,3D}} = h_{\mathrm{vol,2D}}\,\frac{k_{3D}}{k_{2D}}
\label{eq:hvol3d}
\end{equation}
where $k_{2D}=\SI{170}{\watt\per\metre\per\kelvin}$ and $k_{3D}=\SI{1000}{\watt\per\metre\per\kelvin}$ are the solid conductivities $k_{\max}$ used in 2D and 3D, giving $h_{\mathrm{vol,3D}}=\SI{1.18e6}{\watt\per\cubic\metre\per\kelvin}$. The conductivity thus enters the convection designs only through $L_c \approx \SI{29}{\mm}$, which is the same in 2D and 3D and of the order of the design domain size $L$.

\subsection{Conjugate heat transfer simulations}
\label{ssec:cht}

The thermal and hydraulic performance of all 14 heat sinks is evaluated with steady-state CHT simulations in OpenFOAM v13. This section describes the computational domain, the material properties, the governing equations, the boundary conditions, the numerical method, and the computational mesh. The complete simulation setup is publicly available~\cite{CHTcase}, together with the fine meshes of all 14 heat sinks~\cite{CHTmesh}.

\paragraph{\textbf{Computational domain}}
The computational domain, shown in \cref{fig:domain}, reproduces the test section of the small low-speed experimental wind tunnel described in \cref{ssec:experimentalsetup}. It consists of a rectangular channel with a streamwise length of \SI{300}{\mm}, a width of \SI{50}{\mm}, and a height of \SI{40}{\mm}, which gives a hydraulic diameter of $D_h = \SI{44.4}{\mm}$. The \qtyproduct{50 x 50 x 3}{\mm} base plate of the heat sink is embedded into the bottom wall of the channel, so that its top face is aligned with the channel floor, and extends from \SI{85}{\mm} to \SI{135}{\mm} downstream of the inlet. The fins reach a height of about \SI{38}{\mm}, leaving a gap of about \SI{2}{\mm} to the top wall. The domain consists of a fluid region for the air and a solid region for the heat sink, including its base plate, which are coupled at the wetted surface of the heat sink.

\input{Fig3_compdomain}

\paragraph{\textbf{Material properties}}
The material properties of the air and of the heat sinks are listed in \cref{tab:properties}. The properties of air are taken from~\cite{Bergman2011} at approximately \SI{20}{\celsius}. The heat sinks were cast from the aluminum alloy AlSi12 (3.2585), as described in \cref{ssec:manufacturing}. Its density and specific heat capacity are estimated from the values of pure aluminum and silicon~\cite{Bergman2011}. For the thermal conductivity, the manufacturer gives a guide value of \qtyrange{150}{170}{\watt\per\metre\per\kelvin} at \SI{20}{\celsius} for the filler wire used as casting material~\cite{MTC2023}. In the simulations, a lower value of \SI{130}{\watt\per\metre\per\kelvin} is used to account for the lower thermal conductivity of the as-cast material compared with the filler wire, caused by its microstructure and possible casting porosity. The thermal conductivity of cast components strongly depends on the manufacturing process parameters and the resulting microstructure. Since an experimental determination of the thermal conductivity is time-consuming and challenging, and all heat sinks were manufactured under identical process conditions, the same estimated value is used for all heat sinks.

\input{Table1_materialproperties}

\paragraph{\textbf{Governing equations and assumptions}}
The fluid flow is treated as steady, incompressible, and turbulent, with constant material properties. Buoyancy and thermal radiation are neglected. In the fluid region, the Reynolds-averaged Navier--Stokes (RANS) equations are solved together with the energy equation, and turbulence is modeled with the $k$--$\omega$ SST model~\cite{Menter1994}. In the solid region, steady heat conduction is solved, and the two regions are coupled at the fluid--solid interface through continuity of temperature and heat flux.

\paragraph{\textbf{Boundary conditions}}
At the inlet, a uniform velocity of $U = \SI{3.7}{\meter\per\second}$ and a temperature of $T_{\mathrm{in}} = \SI{294.65}{\kelvin}$, similar to the ambient air temperature in the laboratory, are set. The Reynolds number based on the hydraulic diameter of the channel is $Re = \num{11000}$. The inlet values of the turbulent kinetic energy $k$ and the specific dissipation rate $\omega$ are calculated from a turbulence intensity of $I = \SI{2}{\percent}$, which lies in the range of \qtyrange{1}{6}{\percent} typically used for internal flows, and a mixing length of $\ell_m = 0.07 \times D_h = \SI{3.11}{\mm}$~\cite{Versteeg2007}. At the outlet, a gauge pressure of \SI{0}{\pascal} and zero-gradient conditions for the other variables are set. All channel walls are no-slip and adiabatic. A heat load of $\dot{Q} = \SI{25}{\watt}$ is applied uniformly over the bottom face of the base plate, and all other external faces of the solid region are adiabatic.

\paragraph{\textbf{Numerical method}}
The coupled problem is solved with the \texttt{foamMultiRun} solver, which solves the fluid and solid regions in sequence within each iteration and exchanges temperature and heat flux across the fluid--solid interface. Pressure--velocity coupling is handled with the PIMPLE algorithm in steady-state mode. The convective terms of momentum and energy are discretized with second-order schemes, and those of $k$ and $\omega$ with a first-order upwind scheme. Each simulation is run until the residuals of all equations drop below $10^{-4}$, or for a maximum of 3000 iterations. The simulations were run on 16 cores of a node with two Intel Xeon Gold 6326 processors (16 cores each, \SI{2.9}{\giga\hertz}) on the \textit{Woody} high-performance computing cluster at NHR@FAU, and took \qtyrange{6}{20}{\hour} for the finest meshes.

\begin{figure}[htbp]
  \centering
  \setlength{\meshh}{0.40\columnwidth}   
  \begin{subfigure}[b]{0.57\columnwidth}
    \centering
    \begin{tikzpicture}
      \node[anchor=south west,inner sep=0] (img) at (0,0) {\includegraphics[height=\meshh]{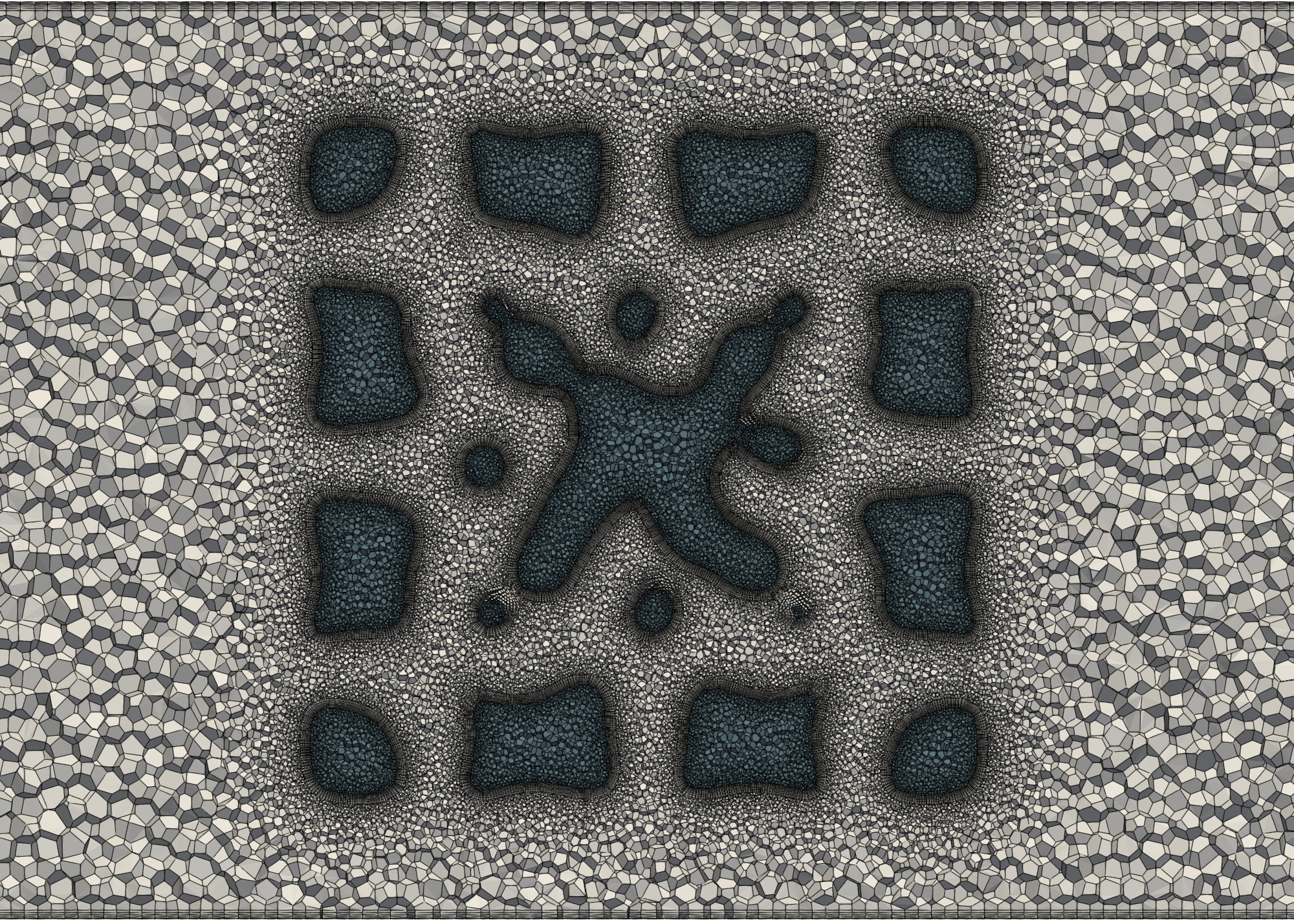}};
      \useasboundingbox (img.south west) rectangle (img.north east);
      \begin{scope}[x={(img.south east)},y={(img.north west)}]
        \def\fx{0.27} \def\fy{0.815} \def\fw{0.12} \def\fh{0.17}
        \draw[rwrot,thick] ({\fx-\fw/2},{\fy-\fh/2}) rectangle ({\fx+\fw/2},{\fy+\fh/2});
        \node[anchor=south east,font=\scriptsize,text=rwrot,fill=white,inner sep=1pt] at ({\fx-\fw/2},{\fy+\fh/2}) {(b)};

        \def\ox{0.04} \def\oy{0.06}   
        \def\aL{0.09}                 
        \fill[white,opacity=0.85,rounded corners=1pt] ({\ox-0.02},{\oy-0.03}) rectangle ({\ox+\aL+0.04},{\oy+1.4*\aL+0.06});
        \draw[-stealth,thick,rwrot]   (\ox,\oy) -- ({\ox+\aL},\oy)       node[anchor=west,font=\scriptsize,inner sep=0.5pt]  {$x$};
        \draw[-stealth,thick,faublau] (\ox,\oy) -- (\ox,{\oy+1.4*\aL})   node[anchor=south,font=\scriptsize,inner sep=0.5pt] {$y$};
      \end{scope}
    \end{tikzpicture}
    \caption{Overview}
    \label{fig:mesh-overview}
  \end{subfigure}\hfill
  \begin{subfigure}[b]{0.41\columnwidth}
    \centering
    \begin{tikzpicture}
      \node[anchor=south west,inner sep=0] (det) at (0,0) {\includegraphics[height=\meshh]{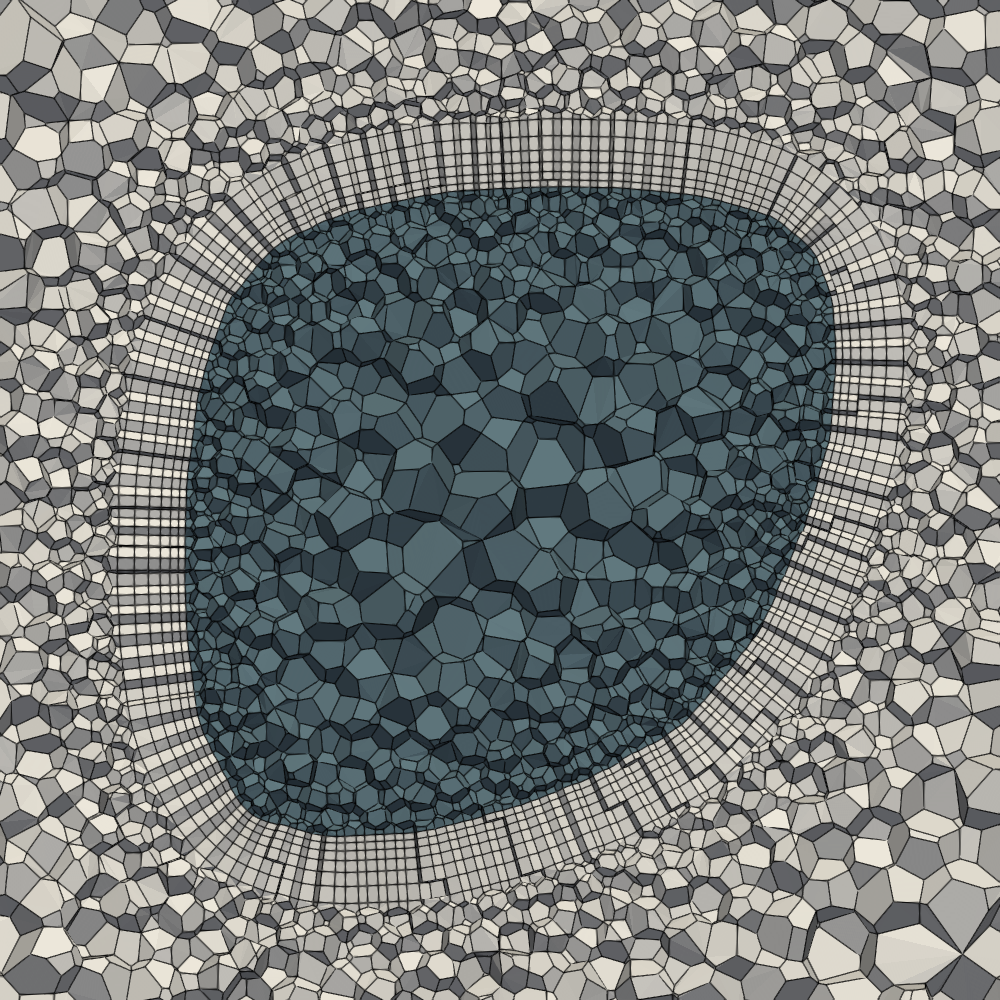}};
      \begin{scope}[x={(det.south east)},y={(det.north west)}]
        \tikzset{meshlabel/.style={font=\scriptsize,fill=white,inner sep=1pt}}
        \node[meshlabel] at (0.50,0.52) {Solid};
        \node[meshlabel,anchor=north west] at (0.03,0.97) {Fluid};
        \node[meshlabel,anchor=south east] (bl) at (0.98,0.02) {Inflation layers};
        \draw[-stealth,thin] (bl.north) -- (0.7,0.225);
      \end{scope}
    \end{tikzpicture}
    \caption{Inflation layers}
    \label{fig:mesh-detail}
  \end{subfigure}
  \caption{Fine mesh of the TO-3D heat sink: (a) polyhedral cells intersecting the horizontal plane $z = \SI{20}{\mm}$, and (b) detail of the inflation layers at the fin surface.}
  \label{fig:mesh}
\end{figure}

\paragraph{\textbf{Computational mesh}}
For each geometry, polyhedral meshes with prismatic inflation layers are generated for the fluid and solid regions with Ansys Fluent Meshing 2024~R2, with matching faces at the interface, and imported into OpenFOAM. The inflation layers on the heat sink surface and the channel walls consist of six layers with a first-layer height of \SI{0.05}{\mm} and a growth ratio of 1.2. The first-layer height was chosen to obtain $y^+ \approx 1$ at $Re = \num{11000}$, so that the viscous sublayer is resolved. The face size on the fluid--solid interface and the maximum cell size in both regions are scaled between three refinement levels by a factor of $\sqrt{2}$, with face sizes of \qtylist{0.283;0.200;0.141}{\mm} and maximum cell sizes of \qtylist{2.83;2.00;1.41}{\mm} for the coarse, medium, and fine levels. The number of inflation layers, their first-layer height, and their growth ratio are the same on all levels. The fine meshes contain between 6.7 and 17.4 million cells. On the fine meshes, the resulting area-averaged $y^+$ on the heat sink surface is 0.98 for PF-7 and 1.08 for TO-3D, with local maxima of 5.2 and 5.7. \Cref{fig:mesh} illustrates the finest mesh of the TO-3D heat sink in a horizontal section at $z = \SI{20}{\mm}$, with the coordinate system of \cref{fig:domain}. The cells are refined towards the heat sink surface, where the inflation layers resolve the thin boundary layer around the fins, as shown in the detail in \cref{fig:mesh-detail}. The three refinement levels are used in a grid convergence study to assess the sensitivity of the thermal performance of the heat sinks to the mesh resolution, as described in \cref{ssec:gci}.

\subsection{Grid convergence}
\label{ssec:gci}

The discretization error of the simulations is estimated with the grid convergence index (GCI)~\cite{Roache1994,Celik2008}, using the three mesh levels of each geometry described in \cref{ssec:cht}. With the subscripts 1, 2, and 3 referring to the fine, medium, and coarse meshes, a representative cell size is defined for each mesh as $h = (V/N_\mathrm{c})^{1/3}$, where $V$ is the volume of the computational domain and $N_\mathrm{c}$ the total number of cells in the fluid and solid regions~\cite{Celik2008}. The refinement ratio between two levels follows as
\begin{equation}
  r_{21} = \frac{h_2}{h_1} = \left(\frac{N_{\mathrm{c},1}}{N_{\mathrm{c},2}}\right)^{1/3}, \qquad
  r_{32} = \frac{h_3}{h_2} = \left(\frac{N_{\mathrm{c},2}}{N_{\mathrm{c},3}}\right)^{1/3}
  \label{eq:gci_r}
\end{equation}
The resulting refinement ratios $r_{21}$ and $r_{32}$ are 1.24 to 1.28 for all geometries, slightly below the value of 1.3 recommended in~\cite{Celik2008}. For a quantity of interest $\phi$ obtained on the three levels, the observed order of accuracy is calculated with a simplified form of the expression in~\cite{Celik2008} for a constant refinement ratio,
\begin{equation}
  p = \frac{\ln\left[(\phi_3-\phi_2)/(\phi_2-\phi_1)\right]}{\ln r}
  \label{eq:gci_p}
\end{equation}
where $r$ is the mean of $r_{21}$ and $r_{32}$. The GCI of the fine mesh is
\begin{equation}
  \mathrm{GCI}_{\mathrm{fine}} = \frac{F_s\,\left|(\phi_1-\phi_2)/\phi_1\right|}{r_{21}^{\,p}-1}
  \label{eq:gci}
\end{equation}
with a safety factor $F_s = 1.25$~\cite{Celik2008}. If $p$ cannot be calculated or lies outside the range $1 \le p \le 3$, the formal order $p = 2$ is used with the more conservative $F_s = 3$~\cite{Roache1994}. In this work, $\phi$ is the thermal resistance $R_{\mathrm{hs}}$ of the heat sink, defined in \cref{ssec:metrics}.

\subsection{Performance metrics}
\label{ssec:metrics}

The heat sinks are compared by their thermal resistance, their pressure drop, and their effective heat transfer coefficient.

\paragraph{\textbf{Thermal resistance}}
The thermal resistance of the heat sink is defined as
\begin{equation}
  R_{\mathrm{hs}} = \frac{T_{\mathrm{base}} - T_{\mathrm{in}}}{\dot{Q}}
  \label{eq:Rhs}
\end{equation}
where $T_{\mathrm{base}}$ is the temperature at the bottom face of the base plate, $T_{\mathrm{in}}$ the air temperature at the inlet, and $\dot{Q}$ the heat load. A lower $R_{\mathrm{hs}}$ means better thermal performance. In the simulations, $T_{\mathrm{base}}$ is the average temperature of the heated face and $\dot{Q} = \SI{25}{\watt}$. The evaluation in the experiments is described in \cref{ssec:experimentalsetup}.

\paragraph{\textbf{Pressure drop}}
The pressure drop $\Delta p$ is the difference between the average pressures at the inlet and the outlet of the computational domain. It is evaluated in the simulations only.

\paragraph{\textbf{Effective heat transfer coefficient}}
To separate the effect of the wetted surface area $A_{\mathrm{w}}$ of the heat sink, an effective heat transfer coefficient is defined as
\begin{equation}
  h_{\mathrm{eff}} = \frac{1}{R_{\mathrm{hs}}\,A_{\mathrm{w}}}
  \label{eq:heff}
\end{equation}
which also accounts for the temperature drop by conduction from the base plate to the wetted surface.
 
\subsection{Experimental setup}
\label{ssec:experimentalsetup}
 
Eight of the heat sinks are tested in a small low-speed wind tunnel, which was designed, manufactured, assembled, and operated in-house following the design rules of Mehta and Bradshaw~\cite{Mehta1979}. A schematic and photographs of the experimental setup are shown in \cref{fig:experimentalsetup}.

\input{Fig5_experimentalsetup}
 
\paragraph{\textbf{Wind tunnel}}
The flow is driven by a centrifugal blower (Sanyo Denki San Ace B97, 9BMB24P2K01) with a rated power of \SI{38.9}{\watt}, operated at a duty cycle of \SI{20}{\percent} for all specimens. This duty cycle was set with the RF-7 heat sink installed to obtain an inlet velocity close to the $U = \SI{3.7}{\metre\per\second}$ of the CHT simulations in \cref{ssec:cht}. As illustrated in \cref{fig:rig-schematic,fig:rig-photo}, the blower outlet is followed by a wide-angle diffuser, which expands the flow to the \qtyproduct{80 x 100}{\milli\metre} cross-section of the settling chamber. To prevent flow separation in the diffuser, screens are placed at its inlet and outlet~\cite{Mehta1979}. In the settling chamber, a honeycomb with \SI{4}{\mm} square cells, a length-to-cell-size ratio of \num{8}, and an open-area ratio of \num{0.79} removes swirl and lateral velocity fluctuations. It is followed by two further screens, which reduce the remaining nonuniformities of the axial velocity. All four screens have an open-area ratio of \num{0.50}. A contraction with an area ratio of \num{4} then accelerates the flow into the \qtyproduct{40 x 50}{\milli\metre} channel and further reduces the velocity nonuniformities~\cite{Mehta1979}. The diffuser, the screens, the honeycomb, and the contraction were additively manufactured from polylactic acid (PLA). After a \SI{30}{\mm} long extension, the flow enters the test section, which reproduces the computational domain of \cref{fig:domain}. All walls of the test section are insulated with a ceramic fiber mat to minimize heat losses. The inlet velocity is measured for each specimen in the extension with a hot-wire anemometer (VOLTCRAFT PL-135HAN) with an accuracy of \SI{\pm0.26}{\metre\per\second} according to the manufacturer.
 
\paragraph{\textbf{Heating and instrumentation}}
The layer stack below the heat sink is shown as a simplified schematic in \cref{fig:rig-stack}, which gives the order of the layers and is not to scale. A \qtyproduct{50.8 x 50.8}{\milli\metre} polyimide film heater (Omega KHLVA-202/10-P) heats a \SI{2}{\mm} aluminum intermediate plate, which spreads the heat and provides a flat contact face for a Hukx FHF05 heat flux sensor (\qtyproduct{50 x 50 x 0.4}{\milli\metre}). A \SI{2}{\mm} aluminum plate lies between the sensor and the \SI{3}{\mm} base plate of the heat sink. The heat sink is fastened to this aluminum plate with four M3 screws through holes in its base plate (\cref{fig:rig-heatsink}). Thermal paste (Thermal Grizzly Kryonaut) is applied at all interfaces, with \SI{1}{\gram} between the base plate and the aluminum plate for every specimen to obtain the same interface conditions, and all layers below the base plate are also enclosed by the ceramic fiber mat. The heat load $\dot{Q}$ entering the heat sink is obtained from the heat flux measured by the sensor, as described below, and was between \SI{24.0}{\watt} and \SI{24.7}{\watt} in all runs. The base temperature $T_{\mathrm{base}}$ is measured by the integrated thermocouple of the sensor, \SI{2}{\mm} below the base plate, and the inlet air temperature $T_{\mathrm{in}}$ is measured upstream of the heat sink. The blower and the heater are controlled, and all signals are recorded at \SI{1}{\hertz}, by an in-house data acquisition system based on an Arduino Uno R4 WiFi microcontroller, which is housed together with the power supply in a separate electronics box.
 
\paragraph{\textbf{Procedure}}
For each experimental run, the blower and the heater are switched on and all sensor data are logged for \SI{30}{\minute}, which is sufficient for the temperatures to reach steady state based on the authors' experience with the setup. The heat load is obtained from the heat flux sensor voltage $E_{\mathrm{s}}$ with the temperature-corrected sensitivity of the sensor~\cite{HuksefluxFHF05},
\begin{equation}
  \dot{Q} = \frac{E_{\mathrm{s}}\,A_{\mathrm{s}}}{S_0\,\big[1 + 0.002\,(T_{\mathrm{base}} - 20)\big]}
  \label{eq:fhf05}
\end{equation}
where $S_0 = \SI{17.13}{\micro\volt\square\metre\per\watt}$ is the sensitivity at \SI{20}{\celsius} given in the calibration certificate, $A_{\mathrm{s}} = \qtyproduct{50 x 50}{\mm}$ the sensor area, and $T_{\mathrm{base}}$ is in \si{\celsius}. $T_{\mathrm{base}}$ and $\dot{Q}$ are averaged over the last \SI{10}{\second} of the run, and $T_{\mathrm{in}}$ over the first \SI{10}{\second}. $R_{\mathrm{hs}}$ is then calculated with \cref{eq:Rhs}. The uncertainty of $R_{\mathrm{hs}}$ combines the calibration uncertainty of $S_0$ of \SI{\pm5}{\percent} with the uncertainty of \SI{\pm1}{\kelvin} of the thermocouple integrated in the heat flux sensor,
\begin{equation}
  u_R = \sqrt{0.05^2 + \left(\frac{\SI{1}{\kelvin}}{T_{\mathrm{base}} - T_{\mathrm{in}}}\right)^2}
  \label{eq:uR}
\end{equation}
which gives \qtyrange{5.3}{7.0}{\percent} for the eight specimens. Since $T_{\mathrm{base}}$ is measured \SI{2}{\mm} below the base plate, the measured $R_{\mathrm{hs}}$ also includes the conduction resistance of the aluminum plate and of two thin paste layers, which are not part of the simulation model.

\subsection{Specimen manufacturing}
\label{ssec:manufacturing}

The eight heat sinks tested in the experiments of \cref{ssec:experimentalsetup} are manufactured in-house by investment casting from AlSi12 (3.2585), and the remaining six are evaluated numerically only. The wax patterns are printed directly from the computer-aided design (CAD) geometries on a 3D~Systems MJP~2500W MultiJet printer from VisiJet M2 CAST wax, with VisiJet M2 SUW as support material, which is dissolved afterwards in an isopropanol bath at \SI{50}{\celsius}. Since the support material is removed completely, complex geometries with many overhangs, such as the TO designs, can be printed without leaving marks from support contact points on the surface, as is common in other additive manufacturing processes. The base plates of the patterns are printed with a thickness of \SI{4}{\mm} instead of \SI{3}{\mm}, which leaves a machining allowance to compensate for warping of the thin plate during printing, investing, and casting. Each pattern is attached to a single cylindrical sprue with a diameter of \SI{10}{\mm} at the center of its base plate, and one heat sink is cast per flask.

The patterns are invested with Prestige Optima investment (Certus). Dewaxing and burnout are performed in a Nabertherm N100 furnace following the cycle recommended for wax patterns by the investment manufacturer, which takes \SI{13}{\hour} and reaches a maximum temperature of \SI{750}{\celsius}, after which the flask is cooled to \SI{300}{\celsius} for casting. The heat sinks are cast in a semi-automated vacuum pressure casting machine (Indutherm VC~650V), which provides the same process parameters for all specimens. For each casting, \SI{100}{\gram} of AlSi12 filler wire (3.2585)~\cite{MTC2023} is melted in a graphite crucible under argon at \SI{720}{\celsius} and cast into the evacuated flask at a flask pressure of \SI{-0.6}{bar} and a casting pressure of \SI{0.4}{bar}. The inert atmosphere, the vacuum, and the casting pressure promote complete filling of the thin features, smooth surfaces, and low porosity.

\begin{figure}[htbp]
  \centering
  \newcommand{\specimen}[1]{%
    \begin{minipage}[t]{0.24\linewidth}\centering
      \includegraphics[width=\linewidth]{Fig6_#1.jpg}\par\footnotesize #1
    \end{minipage}}
  \specimen{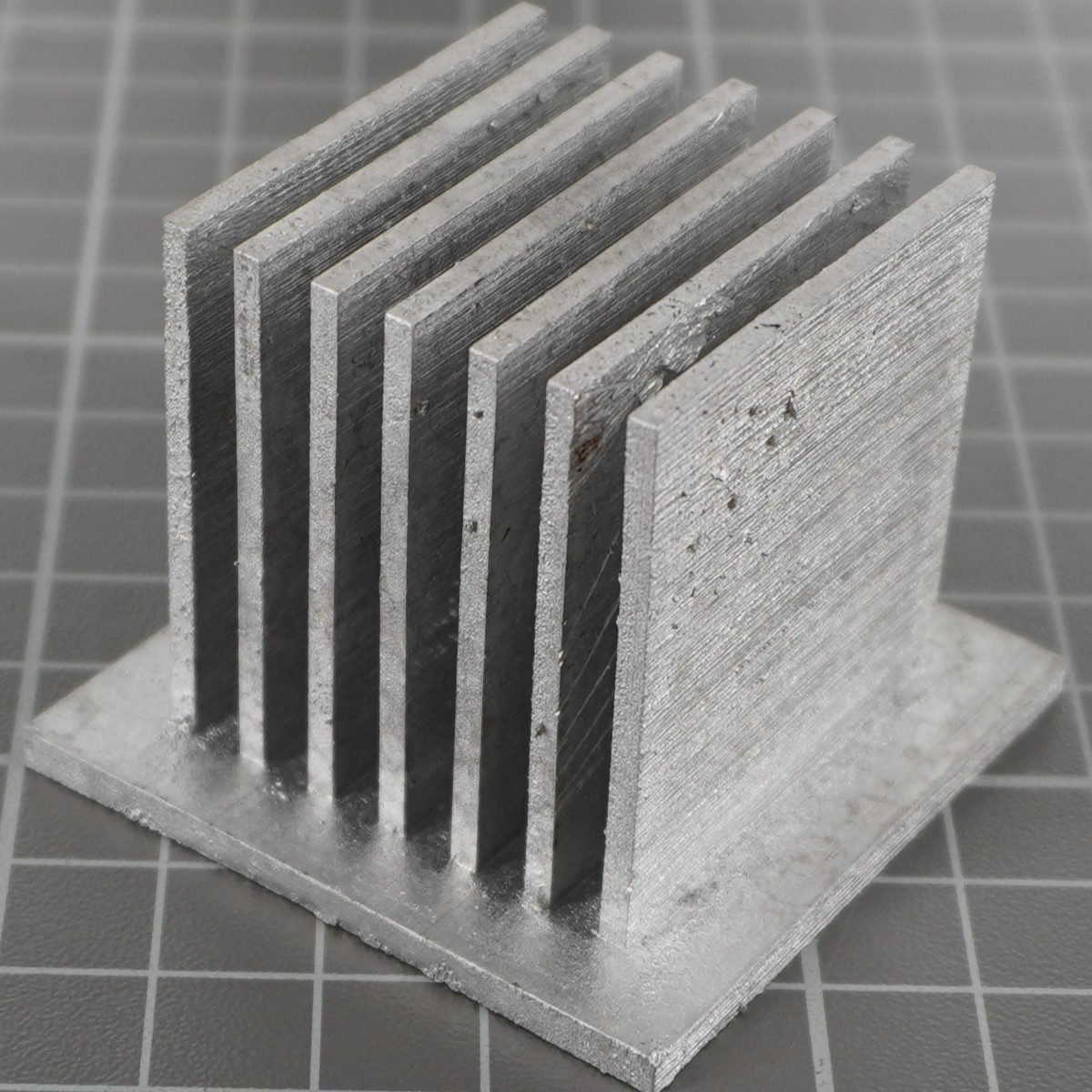}\hfill\specimen{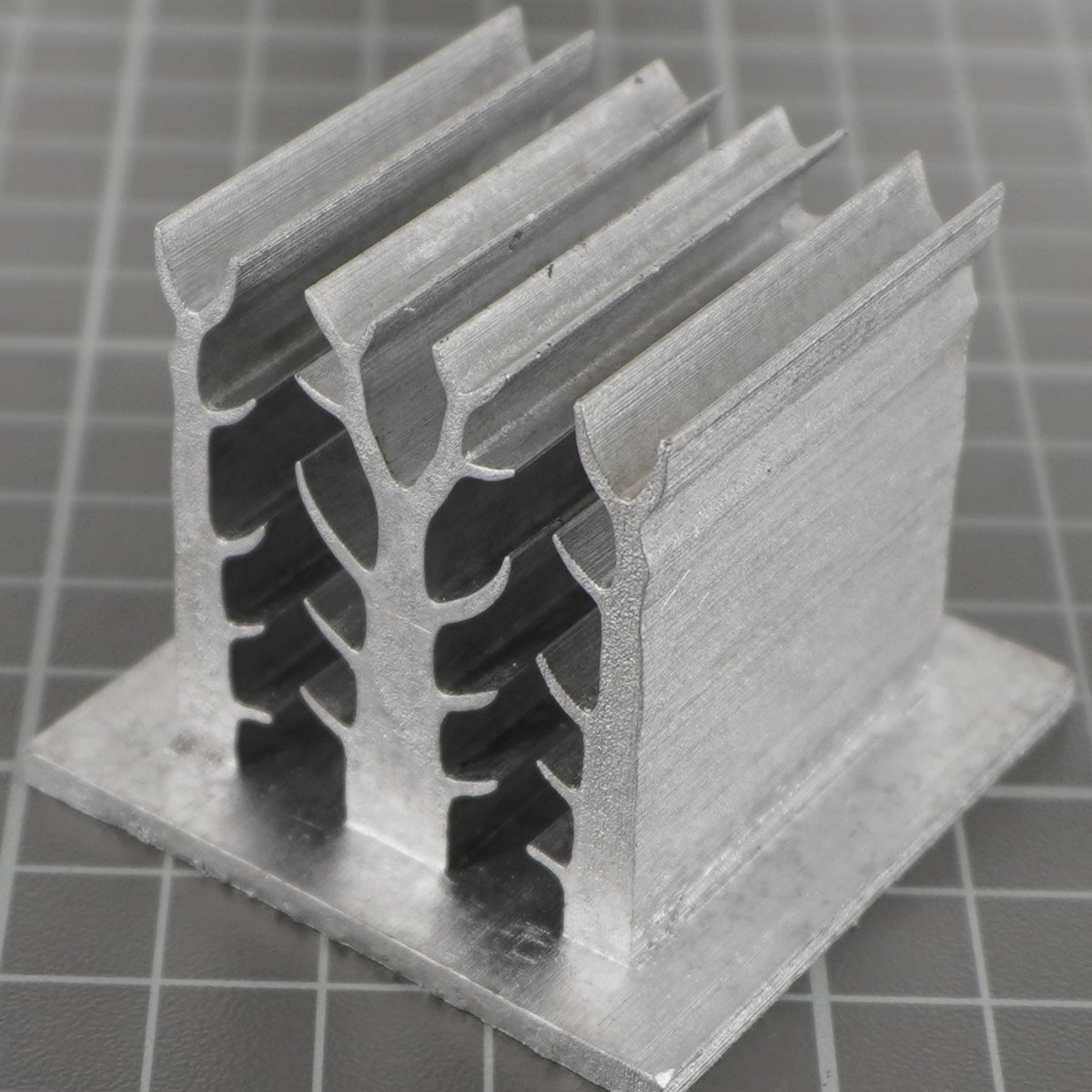}\hfill\specimen{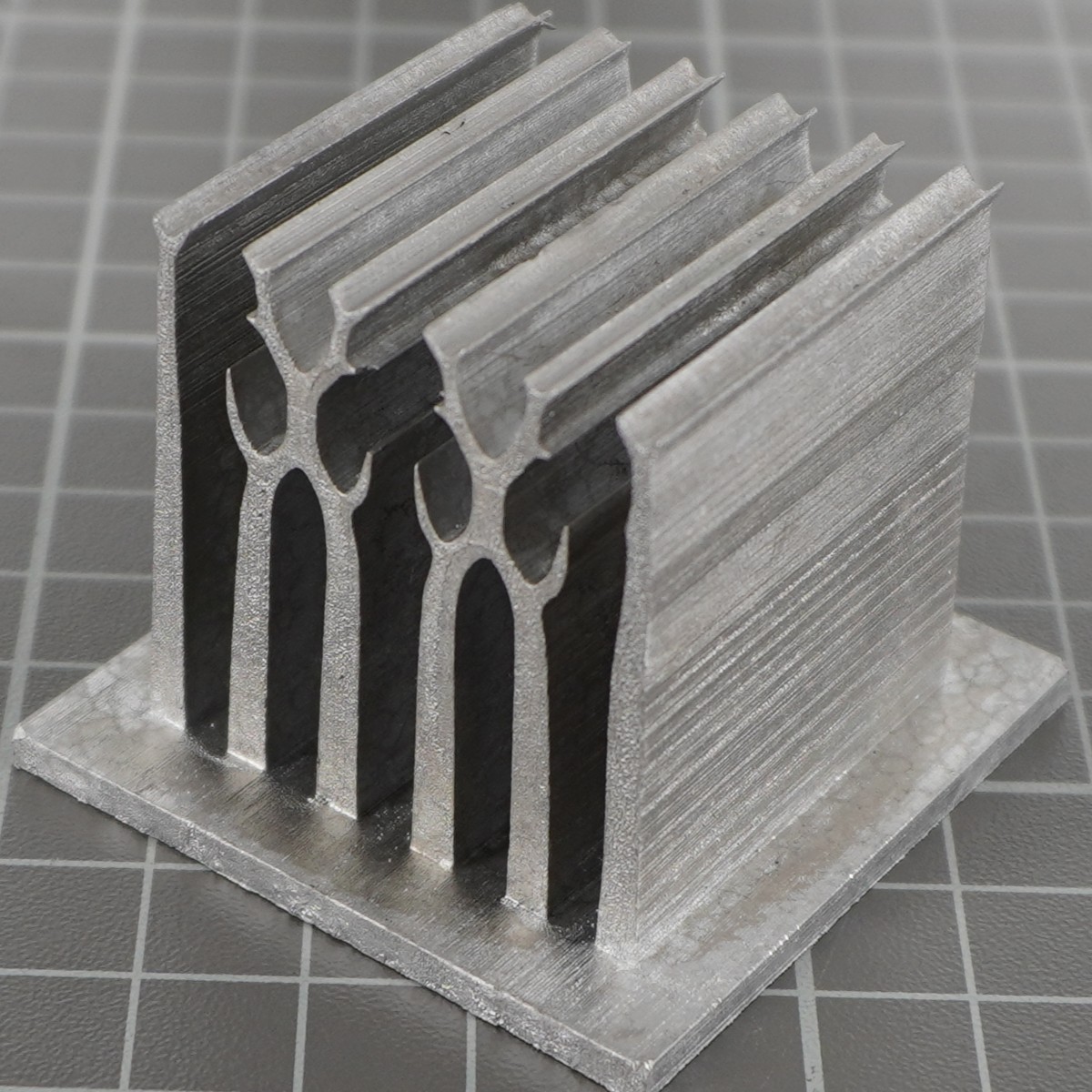}\hfill\specimen{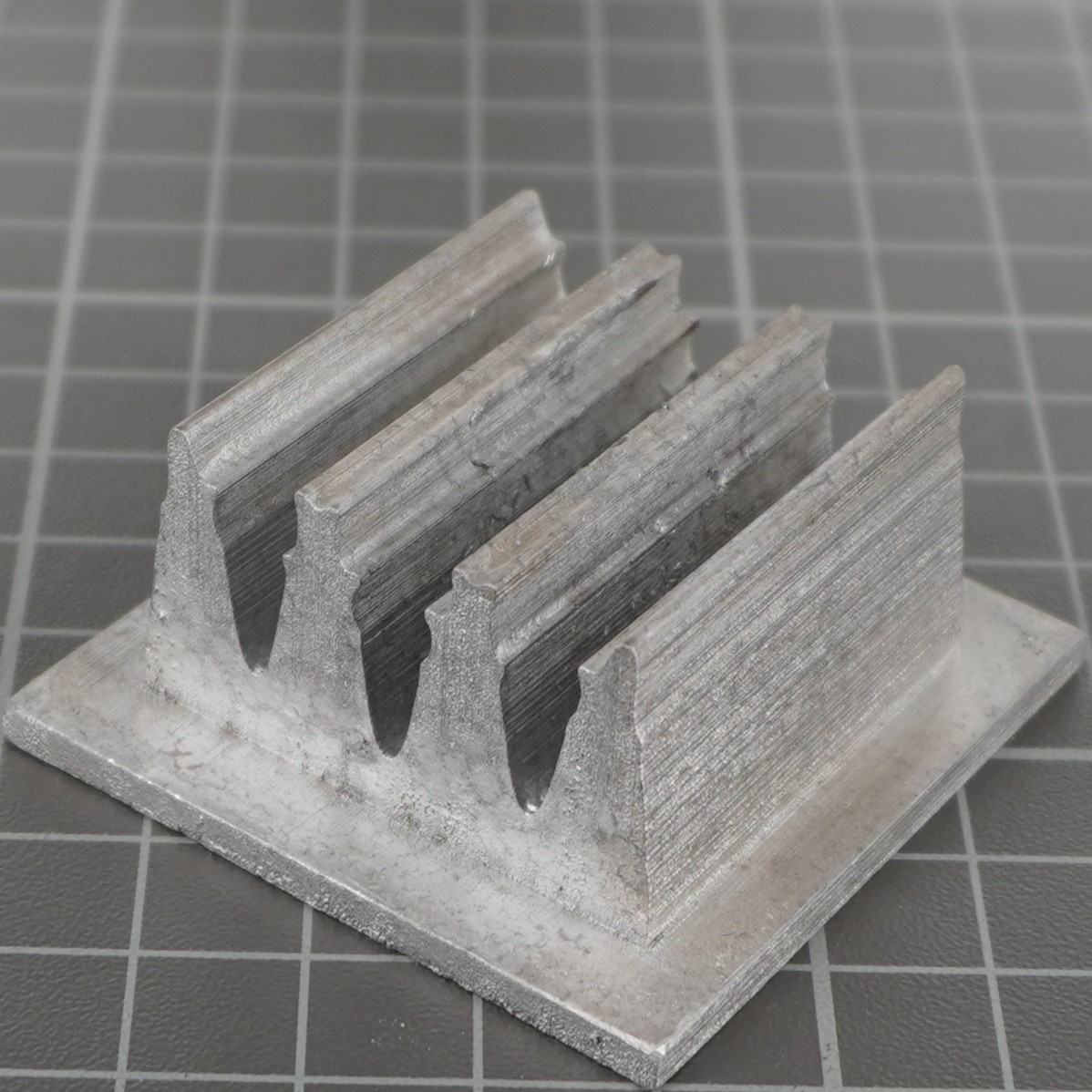}\\[4pt]
  \specimen{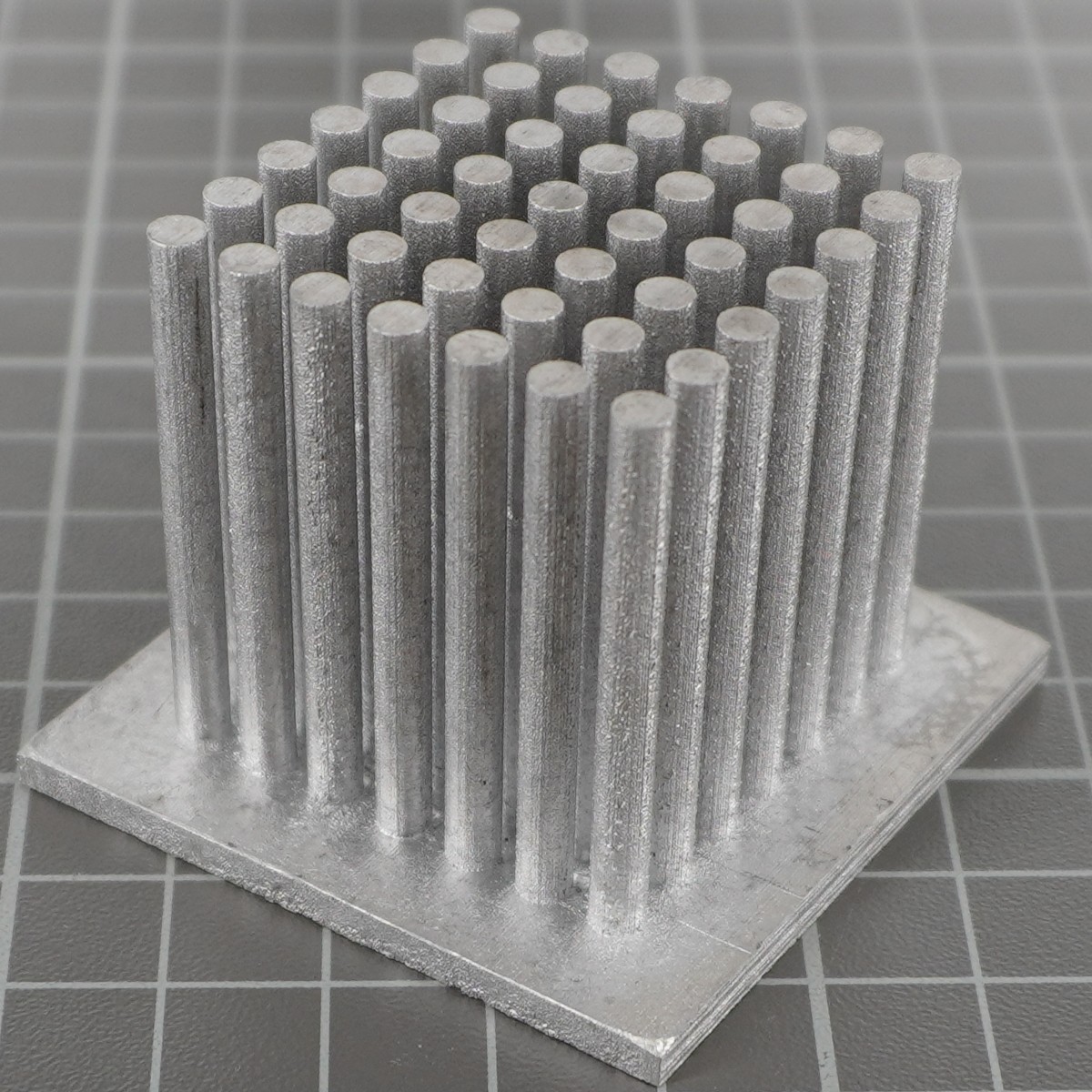}\hfill\specimen{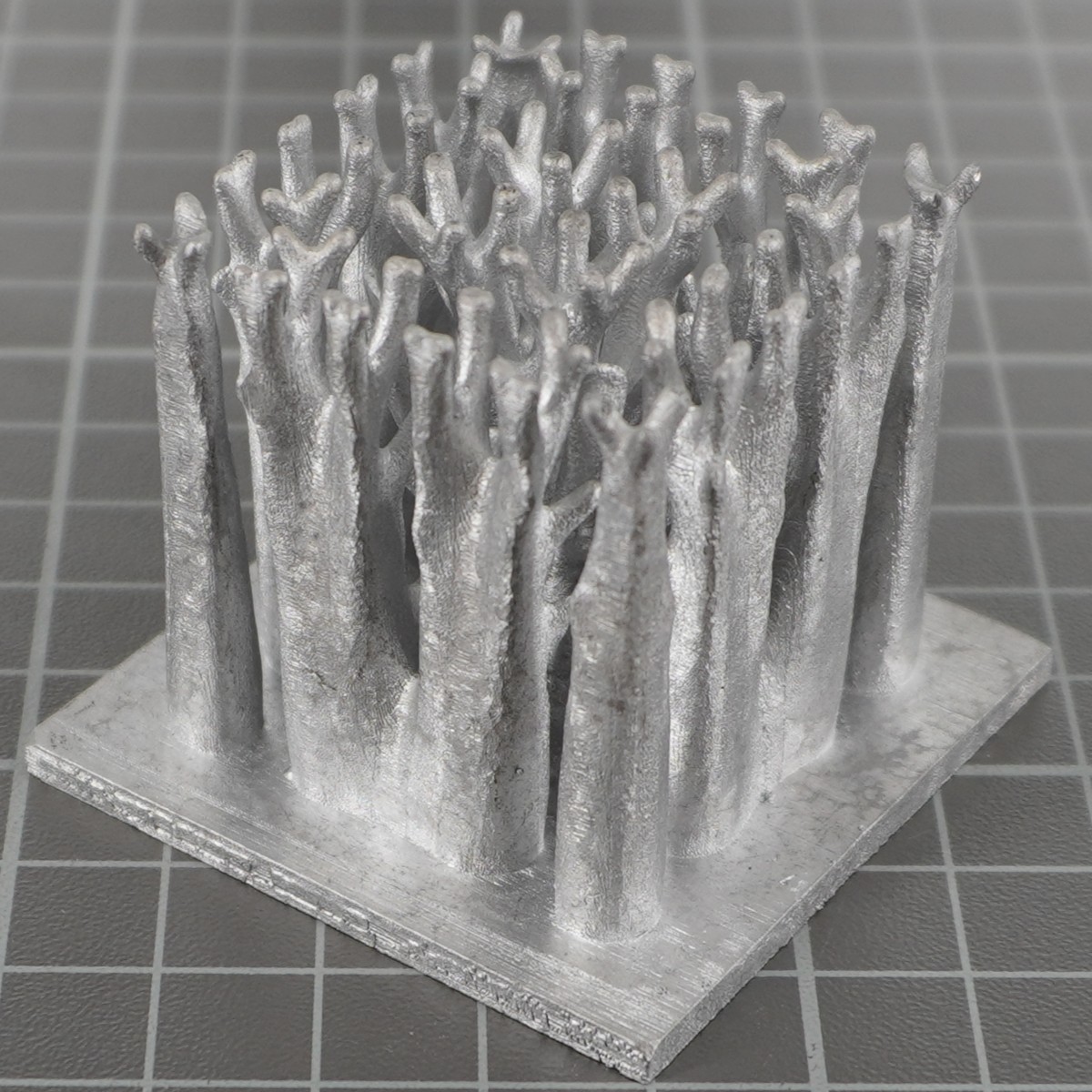}\hfill\specimen{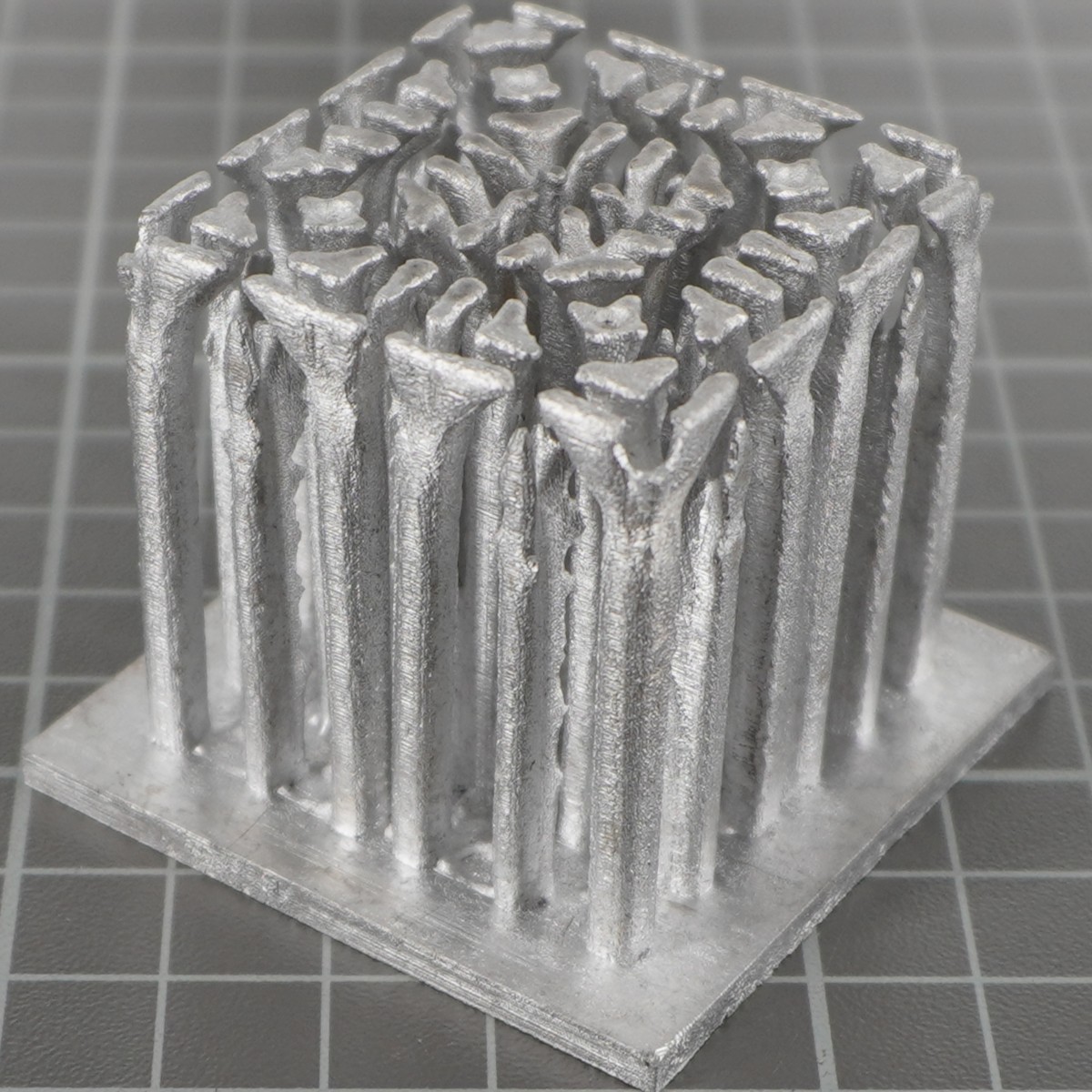}\hfill\specimen{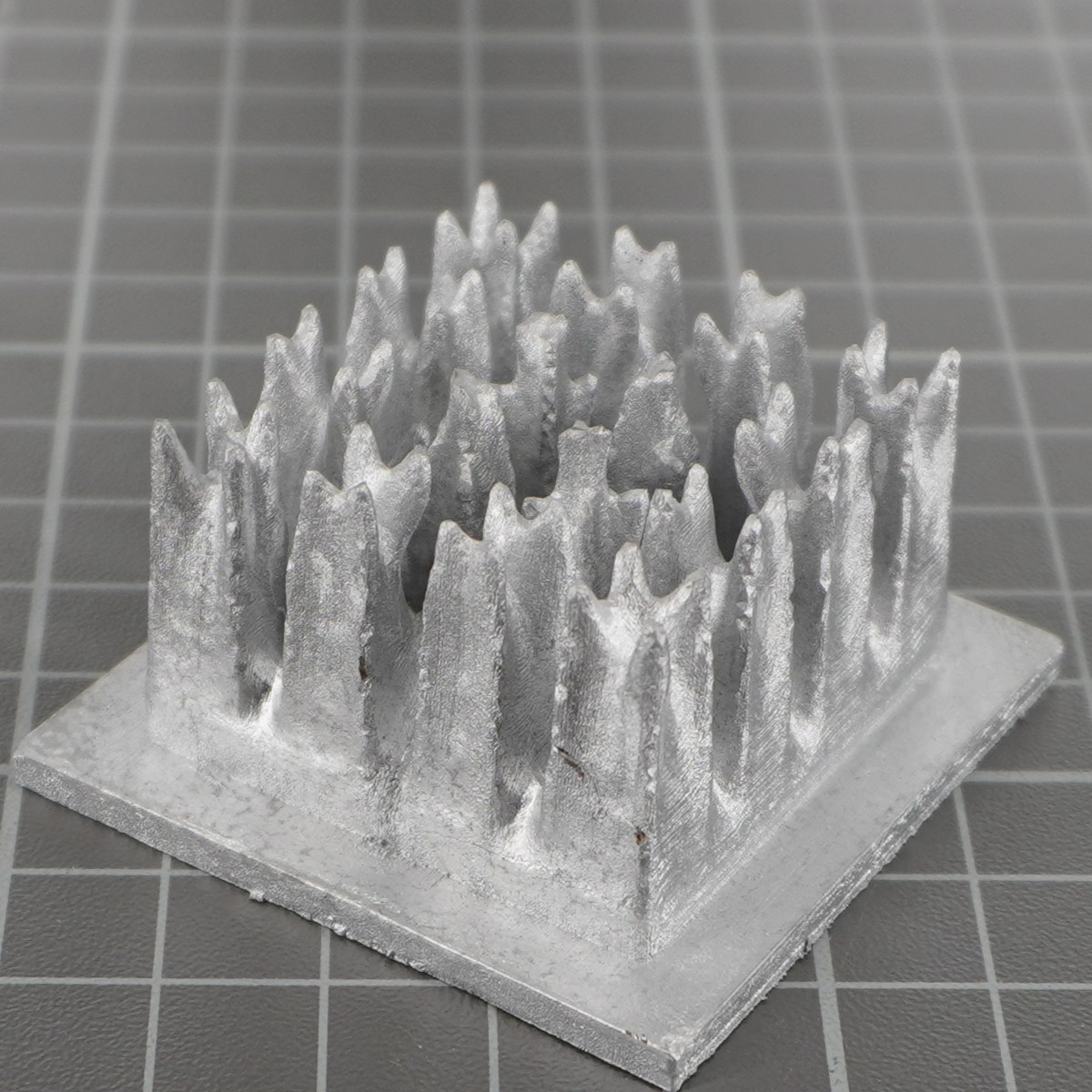}
  \caption{Investment-cast AlSi12 heat sinks used for experimental validation.}
  \label{fig:specimens}
\end{figure}

After casting, the sprue is sawn off, four through holes for the M3 screws are drilled into the base plate, and its bottom face is machined to the final thickness of \SI{3}{\mm}, which gives a flat and smooth contact face for the layer stack described in \cref{ssec:experimentalsetup}. \Cref{fig:specimens} shows the eight cast specimens. \Cref{tab:masses} compares the measured masses of the specimens with the masses calculated from the CAD volumes, minus the four drilled holes, with the density of \cref{tab:properties}. The lower mass of TO-3DR follows from its lower solid volume fraction (\cref{ssec:topo}). The measured masses lie \qtyrange{3}{10}{\percent} below the calculated ones. This difference is attributed mainly to the dimensional tolerances of the printed wax patterns and the thermal contraction of the castings during cooling, which reduce the volume of the specimens compared with the CAD geometries, and possibly to porosity.

\input{Table2_masses}

\section{Results and discussion}
\label{sec:results}

The discretization error of the CHT simulations is assessed first in \cref{ssec:res_gci}, as it sets the accuracy with which the designs can be compared. The thermal and hydraulic performance of all 14 heat sinks is then compared in \cref{ssec:res_performance}, and the simulations are validated against the experimental measurements on the eight cast heat sinks in \cref{ssec:res_validation}. Finally, the computational cost of the TO formulations is discussed in \cref{ssec:res_cost}.

\subsection{Grid and iterative convergence}
\label{ssec:res_gci}

\Cref{tab:gci} lists the thermal resistance $R_{\mathrm{hs}}$ of each heat sink on the three mesh levels, together with the observed order of accuracy $p$ and the resulting $\mathrm{GCI}_{\mathrm{fine}}$. For 11 of the 14 heat sinks, $\mathrm{GCI}_{\mathrm{fine}}$ is below \SI{5}{\percent}, and between the medium and the fine meshes, $R_{\mathrm{hs}}$ changes by less than \SI{2.5}{\percent} for all heat sinks except TO-2DR. For 11 heat sinks, $R_{\mathrm{hs}}$ increases monotonically with mesh refinement, so that coarser meshes underestimate the thermal resistance. The higher $\mathrm{GCI}_{\mathrm{fine}}$ values of RF-7 and PF-4 result from the conservative estimate with $p = 2$ and $F_s = 3$, since their observed order lies outside $1 \le p \le 3$, although their $R_{\mathrm{hs}}$ changes by only about \SI{1.4}{\percent} between the medium and the fine meshes. For TO-2DR, $R_{\mathrm{hs}}$ oscillates between the mesh levels, so that $p$ cannot be calculated and the conservative estimate yields $\mathrm{GCI}_{\mathrm{fine}} = \SI{16.9}{\percent}$. The variation of $R_{\mathrm{hs}}$ across the three levels is nevertheless limited to \SI{3.4}{\percent}, between \qty{1.020}{\kelvin\per\watt} and \qty{1.055}{\kelvin\per\watt}. Since the fine meshes give the smallest discretization error, they are used for all further simulations, and all results in the following sections refer to them.

\input{Table3_gci}

In addition to the discretization error, the iterative convergence of the simulations is assessed from the residuals of the solved equations, the energy balance, and the evolution of $R_{\mathrm{hs}}$. Apart from RF-4, the residuals did not drop below the convergence criterion of $10^{-4}$ given in \cref{ssec:cht}, so that these simulations were stopped after the maximum of 3000 iterations. As shown for PF-7 in \cref{fig:residuals-pf7}, the residuals instead level off at a plateau, which is typical for steady RANS simulations of flows with unsteady features, such as the vortex shedding behind the pins and fins of the heat sinks. In all simulations, the heat flow transferred to the air, obtained by integrating the wall heat flux over the fluid--solid interface, agrees with the applied heat load of \SI{25}{\watt} to within \SI{0.1}{\percent}, and over the final 200 iterations, $R_{\mathrm{hs}}$ varies by at most \SI{\pm0.25}{\percent} and $\Delta p$ by at most \SI{\pm4}{\percent} for all heat sinks, which is small compared with the discretization errors in \cref{tab:gci}. The reported values of $R_{\mathrm{hs}}$ and $\Delta p$ are those of the final iteration. The simulations are therefore considered converged with respect to the quantities of interest.

\subsection{Thermal and hydraulic performance}
\label{ssec:res_performance}

\Cref{fig:performance} shows the thermal resistance $R_{\mathrm{hs}}$ of all 14 heat sinks obtained from the CHT simulations on the fine meshes at the reference inlet velocity of $U = \SI{3.7}{\metre\per\second}$ as a function of the pressure drop $\Delta p$ and of the wetted surface area $A_{\mathrm{w}}$. \Cref{tab:performance} lists the corresponding values together with the effective heat transfer coefficient $h_{\mathrm{eff}}$. In \cref{fig:performance-dp}, the heat sinks follow a general trend from high $R_{\mathrm{hs}}$ at low $\Delta p$ to low $R_{\mathrm{hs}}$ at high $\Delta p$, so that a lower thermal resistance tends to be achieved at the cost of a higher pressure drop. This trend also holds within the plate fin and pin fin groups, connected by the lines in \cref{fig:performance-dp}, and among the TO designs of each dimension. Since $R_{\mathrm{hs}} = 1/(h_{\mathrm{eff}}\,A_{\mathrm{w}})$, a lower $R_{\mathrm{hs}}$ can result from a larger wetted surface area or from a higher $h_{\mathrm{eff}}$, which are separated in \cref{fig:performance-area} by the lines of constant $h_{\mathrm{eff}}$.

\input{Fig7_performance}

The rectangular plate fin heat sinks cause the lowest pressure drops, similar to those of the 2D TO designs, but the highest thermal resistances apart from the convection designs. From RF-4 to RF-7, the larger surface area lowers $R_{\mathrm{hs}}$ by \SI{29}{\percent}, at a \SI{20}{\percent} higher $\Delta p$. At the same time, $h_{\mathrm{eff}}$ decreases slightly, so that the additional surface area is used less effectively.

\input{Table4_performance}

The pure conduction design TO-2D serves as the base case for the two additional 2D formulations. Its $R_{\mathrm{hs}}$, $\Delta p$, and $h_{\mathrm{eff}}$ lie within the range of the plate fins, but it is outperformed by RF-6, which achieves both a lower $R_{\mathrm{hs}}$ and a lower $\Delta p$ with a slightly larger surface area. The maximum length-scale constraint of TO-2DR increases $A_{\mathrm{w}}$ by \SI{16}{\percent} compared with TO-2D and lowers $R_{\mathrm{hs}}$ by the same amount, at a \SI{9}{\percent} higher $\Delta p$. TO-2DR thereby reaches the $R_{\mathrm{hs}}$ of RF-7 within the numerical uncertainty, with less surface area and a higher $h_{\mathrm{eff}}$. TO-2DC has the highest $R_{\mathrm{hs}}$ of all designs. Its material is concentrated near the heated face, which gives the smallest surface area of all designs, and its higher $h_{\mathrm{eff}}$ cannot compensate for this.

The pin fin heat sinks outperform the plate fins thermally at every $N$, but at a considerably higher pressure drop. At a similar surface area, their $R_{\mathrm{hs}}$ is \qtyrange{26}{28}{\percent} lower, while their $\Delta p$ is more than three times higher. The difference lies in $h_{\mathrm{eff}}$, which is higher for every pin fin heat sink than for any plate fin heat sink. Along the rectangular plate fins, the thermal boundary layers develop continuously over the full fin length, whereas the pin fins repeatedly interrupt the boundary layers, and the wakes behind the pins promote the mixing of the fluid between the pins and enhance the heat transfer rate. These flow features, which increase the heat transfer, also increase the flow resistance of the array and thus its pressure drop. As for the plate fins, a higher pin count increases the surface area and lowers $R_{\mathrm{hs}}$, down to \SI{0.76}{\kelvin\per\watt} for PF-7, the lowest of all designs, while $h_{\mathrm{eff}}$ decreases.

In both benchmark groups, a higher fin count therefore trades $h_{\mathrm{eff}}$ for surface area. Since all benchmark designs have the same solid volume fraction, a larger surface area can only be obtained with thinner fins or pins. Thinner members conduct the heat less effectively from the base plate to their tips, which lowers their fin efficiency, and the narrower passages between them reduce the flow velocity near the surfaces. As long as the gain in surface area outweighs the loss in $h_{\mathrm{eff}}$, $R_{\mathrm{hs}}$ decreases. The same trade-off applies to the TO designs, in which the maximum length-scale constraint takes the role of the fin count.

The 3D base case TO-3D reaches an $R_{\mathrm{hs}}$ comparable to that of PF-6 with less surface area, which gives the highest $h_{\mathrm{eff}}$ of all designs. Its thick, connected members conduct the heat well from the base plate into the whole structure, so that the wetted surface stays close to the base temperature. These members, however, block a large part of the channel cross-section, as shown in \cref{fig:velocity-to3d}, which results in the highest pressure drop of all designs. The anisotropic maximum length-scale constraint of TO-3DR addresses this drawback. Its thinner members increase the surface area by \SI{24}{\percent} and reduce $\Delta p$ by \SI{39}{\percent}, while $R_{\mathrm{hs}}$ remains almost unchanged, although TO-3DR contains \SI{26}{\percent} less solid material. TO-3DR thereby outperforms PF-4 and PF-5 in both metrics, and compared with PF-6, it trades a \SI{4}{\percent} higher $R_{\mathrm{hs}}$ for a \SI{19}{\percent} lower $\Delta p$, with \SI{28}{\percent} less solid material than the pin fins.

\Cref{fig:velocity} shows the velocity magnitude at about mid-height of the fins, $z = \SI{20}{\mm}$, for TO-3D and TO-3DR together with PF-6 as the benchmark. In PF-6, the air flows through the straight passages between the rows of pins, and wakes form behind each pin. In TO-3D, the large central member and the thick outer members divert most of the flow around the heat sink, so that high-velocity jets of up to about \SI{11}{\metre\per\second} form along the side walls of the channel, while the flow through the center of the heat sink is slow and a large low-velocity wake forms behind it. In TO-3DR, the anisotropic maximum length-scale constraint results in slender members arranged in rows parallel to the flow, similar to the pin array, which leave straight passages between them. The air passes through the heat sink along these passages, and since the members are thinner than the pins of PF-6, the flow is less obstructed, which is consistent with the \SI{19}{\percent} lower pressure drop of TO-3DR. The flow fields also show that the air can bypass the heat sink through the gaps of \SI{5}{\mm} between the design domain and the side walls and of about \SI{2}{\mm} to the top wall. The more a design obstructs the flow, the larger the share of the air that takes these bypasses, as the jets along the side walls of TO-3D show. Part of the pressure drop is then spent on accelerating air that does not reach the wetted surface.

\input{Fig8_velocity}

As in 2D, the convection formulation yields a compact design, and TO-3DC has a \SI{37}{\percent} smaller surface area than TO-3D. Its pressure drop is \SI{57}{\percent} lower than that of TO-3D, but its $R_{\mathrm{hs}}$ is 2.1 times higher, and its $h_{\mathrm{eff}}$ is the lowest of the 3D designs. The poor performance of both convection designs results from the density-independent sink term of \cref{eq:case1pde}. Since this term removes heat in proportion to the volume of the solid rather than to its wetted surface area, the optimization does not reward the creation of surface area and therefore favors compact designs. Under forced convection, however, heat is removed only at the wetted surface, so that these compact designs perform poorly.

The best compromises between thermal and hydraulic performance are given by the Pareto front, which is formed by the heat sinks for which no other design achieves both a lower $R_{\mathrm{hs}}$ and a lower $\Delta p$, marked by the gray band in \cref{fig:performance-dp}. Among the investigated designs, it comprises the four plate fin heat sinks, TO-2DR, TO-3DR, PF-6, and PF-7. Of the TO designs, only those with the maximum length-scale constraint lie on the Pareto front, whereas the base cases TO-2D and TO-3D are outperformed by RF-6 and PF-6, and the convection designs TO-2DC and TO-3DC are outperformed even by RF-4. Along the Pareto front, the extruded designs offer the lowest pressure drops and the 3D designs the lowest thermal resistances. For applications in which the available blower pressure is limited, extruded designs such as the plate fins or TO-2DR are therefore preferable, whereas 3D designs such as TO-3DR and the pin fins are preferable when a higher pressure drop can be delivered.

These results can be compared with previous studies. Haertel~et~al.~\cite{Haertel2018} obtained up to \SI{13.6}{\percent} lower thermal resistance than size-optimized parallel plate fins at the same pressure drop with a pseudo 3D TO formulation that resolves the flow. In the present work, the conduction-only design TO-2D is outperformed by RF-6, and only with the maximum length-scale constraint does TO-2DR reach the performance of RF-7, within the numerical uncertainty. However, the $R_{\mathrm{hs}}$ of the plate fins still decreases from RF-6 to RF-7 at only a moderate increase in $\Delta p$, so that a plate fin heat sink with more fins can be expected to outperform TO-2DR. In 2D, a conduction-only formulation therefore approaches, but does not exceed, the performance of plate fins, while it is computationally much cheaper than formulations that resolve the flow. Rogié and Andreasen~\cite{Rogi2023} found that restricting the solid features to a single direction reduces the performance compared with fully 3D designs, which agrees with the lower thermal resistances of the 3D designs on the Pareto front compared with the extruded ones. Dede~et~al.~\cite{Dede2015} showed experimentally that a heat sink obtained from a conduction-based formulation with a design-dependent convection term, also made of AlSi12, outperforms conventional plate and pin fin heat sinks under impinging air flow. TO-3DR likewise outperforms PF-4 and PF-5 in both thermal resistance and pressure drop in the present configuration.

\subsection{Experimental validation}
\label{ssec:res_validation}

\Cref{fig:validation} compares the measured thermal resistance of the eight cast heat sinks with the CHT simulations. The error bars of the simulations show the discretization uncertainty $\mathrm{GCI}_{\mathrm{fine}}$ from \cref{ssec:res_gci}, and those of the experiments the measurement uncertainty $u_R$ from \cref{eq:uR}. Both are uncertainty estimates for a single simulation or measurement per heat sink. Since the blower was operated at the same duty cycle for all specimens, the measured inlet velocity depended on the flow resistance of each heat sink. It was \SI{3.7}{\metre\per\second} for RF-7, TO-2D, TO-2DR, and TO-3DC, as in the simulations, but lower for the designs with the highest pressure drops, with \SI{3.3}{\metre\per\second} for PF-7 and TO-3D and \SI{3.45}{\metre\per\second} for TO-3DR, and slightly higher, \SI{3.8}{\metre\per\second}, for TO-2DC. For these four heat sinks, the simulations were repeated at the measured inlet velocities, with the inlet values of $k$ and $\omega$ obtained as described in \cref{ssec:cht}. These simulations were run on the fine meshes only, so that no GCI is available for them and their error bars are not shown. Their discretization error is expected to be similar to that of the simulations at \SI{3.7}{\metre\per\second}.

\input{Fig9_validation}

For the four heat sinks tested at \SI{3.7}{\metre\per\second}, the measured $R_{\mathrm{hs}}$ is \SI{8}{\percent}, \SI{10}{\percent}, and \SI{17}{\percent} higher than the simulated one for RF-7, TO-2D, and TO-2DR, and agrees to within about \SI{1}{\percent} for TO-3DC. For PF-7, TO-3D, and TO-3DR, the simulations at the measured inlet velocities reduce the deviation from \qtyrange{5}{12}{\percent} to \qtyrange{1}{5}{\percent}, while TO-2DC is discussed separately below. Over all eight heat sinks, the measured and simulated $R_{\mathrm{hs}}$ deviate by \SI{6.8}{\percent} on average, which is of the same order as the experimental uncertainty. The experiments also reproduce the ranking of the designs. The order changes only between TO-3D and TO-3DR, whose simulated $R_{\mathrm{hs}}$ at the measured inlet velocities differ by less than \SI{1}{\percent}, and between RF-7 and TO-2DR, whose simulated $R_{\mathrm{hs}}$ differ by less than their numerical uncertainty, as discussed in \cref{ssec:res_performance}.

Apart from the convection designs, the measured $R_{\mathrm{hs}}$ is systematically higher than the simulated one. Several effects that are not included in the simulation model contribute to this offset. The base temperature is measured \SI{2}{\mm} below the base plate, so that the measured $R_{\mathrm{hs}}$ also includes the conduction resistance of the aluminum plate and of two paste layers. In addition, the thermal conductivity of the cast AlSi12 is not known exactly, and the value of \SI{130}{\watt\per\metre\per\kelvin} assumed in \cref{ssec:cht} may overestimate it. The sensitivity of the heat flux sensor is known only to within \SI{\pm5}{\percent}, which shifts all measured values in the same direction. Furthermore, the cast specimens contain less material than their CAD geometries (\cref{tab:masses}), which reduces the conduction from the base plate into the members. The larger this mass deficit, the larger the deviation between measurement and simulation tends to be. TO-3DR has the smallest mass deficit and deviates by only about \SI{1}{\percent}, whereas TO-2D, with one of the largest mass deficits, deviates by about \SI{10}{\percent}.

TO-2DC is the only heat sink for which the measured $R_{\mathrm{hs}}$ is clearly lower than the simulated one, by \SI{9}{\percent} at the measured inlet velocity. Its compact solid block faces the flow with a large blunt surface, behind which the flow separates and forms a large wake. A likely cause of the deviation is the steady RANS approach, which does not resolve the unsteady vortex shedding behind such blunt bodies and therefore may underpredict the mixing and the heat transfer in the wake.

\subsection{Computational cost}
\label{ssec:res_cost}

The conduction-only formulations are computationally inexpensive. On the hardware described in \cref{ssec:topo}, the optimization took \SI{28}{\minute} for TO-2DC, \SI{1}{\hour}~\SI{17}{\minute} for TO-2D, and \SI{1}{\hour}~\SI{52}{\minute} for TO-2DR, and in 3D, \SI{2}{\hour}~\SI{25}{\minute} for TO-3DC and \SI{5}{\hour}~\SI{21}{\minute} for TO-3D. Each of these optimizations therefore required less time than a single CHT simulation on the fine mesh, which took \qtyrange{6}{20}{\hour} (\cref{ssec:cht}), whereas a parametric optimization of a conventional heat sink requires a CHT evaluation for every design candidate. The anisotropic maximum length-scale constraint of TO-3DR is the exception. It requires the ten moment fields of \cref{eq:mls_moments} to be solved in each iteration, in addition to the temperature and the filtered density, which considerably increases the number of degrees of freedom and the memory demand. The optimization of TO-3DR took about \SI{55}{\hour} on 32 cores, about ten times as long as TO-3D on half the number of cores. This cost is the main limitation of the anisotropic constraint in its current form.

\section{Conclusions}
\label{sec:conclusions}

This work compared heat sinks obtained from conduction-based TO formulations in 2D and 3D with conventional plate fin and pin fin heat sinks of the same target solid volume fraction under forced air convection. All 14 designs were evaluated with CHT simulations, and eight of them were investment cast from AlSi12 and tested in a wind tunnel. The main conclusions are:
\begin{enumerate}
  \item Without a length-scale constraint, the pure conduction formulation yields thick, compact members. TO-2D is outperformed by the plate fin heat sink RF-6, and TO-3D, despite the highest $h_{\mathrm{eff}}$ of all designs, causes the highest pressure drop and is outperformed by PF-6.
  \item The maximum length-scale constraint makes the conduction-based designs competitive. TO-2DR reaches the thermal resistance of RF-7 within the numerical uncertainty, although a plate fin heat sink with more fins can be expected to outperform it, and the new anisotropic constraint of TO-3DR reduces the pressure drop of TO-3D by \SI{39}{\percent} at almost the same thermal resistance and with \SI{26}{\percent} less material. TO-2DR and TO-3DR are the only TO designs on the Pareto front, and TO-3DR outperforms PF-4 and PF-5 in both thermal resistance and pressure drop.
  \item The density-independent convective sink is not suitable for forced convection. Since it does not reward surface area, it yields compact designs with the highest thermal resistances of all heat sinks, which are outperformed even by RF-4.
  \item At a fixed solid volume fraction, a larger surface area requires thinner members, so that $h_{\mathrm{eff}}$ decreases as the surface area increases. Along the Pareto front, extruded designs offer the lowest pressure drops and 3D designs the lowest thermal resistances, so that the choice between them depends on the available blower pressure.
  \item The measured thermal resistances deviate from the simulations by \SI{6.8}{\percent} on average, which is of the same order as the experimental uncertainty, and the experiments reproduce the ranking of the designs. Apart from the convection designs, the measurements lie systematically above the simulations, which is attributed to the layer stack below the base plate, the uncertain thermal conductivity of the cast alloy, the sensor calibration, and the lower material content of the castings. Only for the blunt TO-2DC design is the measured thermal resistance clearly lower, which indicates that steady RANS underpredicts the heat transfer in its separated wake.
  \item The conduction-based optimizations required between \SI{28}{\minute} and \SI{5}{\hour}~\SI{21}{\minute}, less than a single CHT simulation on the fine mesh, so that a complete TO design costs less than the evaluation of one candidate in a parametric CFD optimization. The anisotropic constraint is the exception, with about \SI{55}{\hour} on 32 cores for TO-3DR.
\end{enumerate}

Overall, a maximum length-scale constraint turns conduction-based TO into a competitive design method for forced convection heat sinks, without resolving the flow during the optimization. All eight tested designs, including the thin members of the constrained TO designs, were manufactured by investment casting from printed wax patterns, which shows that such geometries can be produced from an established aluminum casting alloy without metal additive manufacturing. The present study is limited to a single inlet velocity and a single solid volume fraction, and the computational cost of the anisotropic constraint currently limits its use for larger design domains. A more efficient formulation of the anisotropic constraint remains an open question.

\section*{CRediT authorship contribution statement}
\textbf{Serouj Djabraian:} Conceptualization, Methodology, Software, Validation, Formal analysis, Investigation, Data curation, Visualization, Writing -- original draft, Writing -- review \& editing.
\textbf{Fabian Teichmann:} Supervision, Writing -- review \& editing.
\textbf{Sebastian Müller:} Conceptualization, Methodology, Resources, Supervision, Writing -- review \& editing.

\section*{Declaration of competing interest}
The authors declare that they have no known competing financial interests or personal relationships that could have appeared to influence the work reported in this paper.

\section*{Funding}
This research did not receive any specific grant from funding agencies in the public, commercial, or not-for-profit sectors.

\section*{Data availability}
The OpenFOAM case used for the CHT simulations is available at \url{https://github.com/fau-lgt/OpenFOAM13-CHT-HeatSink}~\cite{CHTcase}, and the fine meshes of all 14 heat sinks at \url{https://doi.org/10.5281/zenodo.24110990}~\cite{CHTmesh}. Further data are available from the corresponding author upon reasonable request.

\section*{Acknowledgments}
The authors gratefully acknowledge the scientific support and HPC resources provided by the Erlangen National High Performance Computing Center (NHR@FAU) of the Friedrich-Alexander-Universität Erlangen-Nürnberg (FAU). The hardware is partially funded by the German Research Foundation (DFG).

\appendix
\counterwithin*{figure}{section}

\section{Iterative convergence}
\label{app:convergence}

\Cref{fig:residuals} compares the residuals of PF-7, as an example of the OpenFOAM CHT simulations that did not reach the convergence criterion, with those of RF-4, which reached it.

\input{FigA1_convergence}

\bibliographystyle{elsarticle-num} 
\bibliography{references}

%% file: nomenclature.tex
\begin{table*}[!t]
  \footnotesize
  \setlength{\tabcolsep}{3pt}
  \renewcommand{\arraystretch}{1.05}
  \newcommand{\nomhead}[1]{\multicolumn{2}{@{}l}{\textbf{#1}}\\[1pt]}
  \fbox{%
  \begin{minipage}{\dimexpr\textwidth-2\fboxsep-2\fboxrule\relax}
    \textbf{Nomenclature}\par\smallskip
    \begin{minipage}[t]{0.33\linewidth}
      \begin{tabular}[t]{@{}p{0.17\linewidth}>{\raggedright\arraybackslash}p{0.80\linewidth}@{}}
        \nomhead{Latin symbols}
        $A_{\mathrm{s}}$ & sensor area (\si{\square\metre}) \\
        $A_{\mathrm{w}}$ & wetted surface area (\si{\square\metre}) \\
        $c_p$ & specific heat capacity (\si{\joule\per\kilogram\per\kelvin}) \\
        $D$ & pin diameter (\si{\mm}) \\
        $D_h$ & hydraulic diameter (\si{\mm}) \\
        $d_z$ & plate thickness for $h_{\mathrm{vol,2D}}$ (\si{\mm}) \\
        $E_{\mathrm{s}}$ & sensor voltage (\si{\volt}) \\
        $F_s$ & safety factor of the GCI \\
        $f_0$ & objective function; zeroth-order source term \\
        $H_{\mathrm{fin}}$ & fin height (\si{\mm}) \\
        $h$ & representative cell size (\si{\metre}) \\
        $h_{\mathrm{eff}}$ & effective heat transfer coefficient (\si{\watt\per\square\metre\per\kelvin}) \\
        $h_o$ & surface convection coefficient (\si{\watt\per\square\metre\per\kelvin}) \\
        $h_{\mathrm{vol}}$ & volumetric sink coefficient (\si{\watt\per\cubic\metre\per\kelvin}) \\
        $I$ & turbulence intensity \\
        $k$ & thermal conductivity (\si{\watt\per\metre\per\kelvin}); turbulent kinetic energy (\si{\square\metre\per\square\second}) \\
        $k_{\mathrm{SIMP}}$ & interpolated thermal conductivity (\si{\watt\per\metre\per\kelvin}) \\
        $L$ & edge length of the design domain (\si{\mm}) \\
        $L_c$ & thermal decay length (\si{\mm}) \\
        $\ell$ & extrusion depth of the 2D designs (\si{\mm}) \\
        $\ell_m$ & turbulent mixing length (\si{\mm}) \\
        $M_{ij}$ & local structure tensor \\
        $m$ & mass of a specimen (\si{\gram}) \\        
        $N$ & fin count \\
      \end{tabular}
    \end{minipage}\hfill
    \begin{minipage}[t]{0.33\linewidth}
      \begin{tabular}[t]{@{}p{0.17\linewidth}>{\raggedright\arraybackslash}p{0.80\linewidth}@{}}
        \nomhead{\strut}
        $N_\mathrm{c}$ & number of cells \\
        $p$ & fin pitch (\si{\mm}); observed order of accuracy; pressure (\si{\pascal}) \\
        $p_{\mathrm{SIMP}}$ & SIMP penalization factor \\
        $p_\alpha$ & smoothed moments of $\theta^2$ \\
        $\Delta p$ & pressure drop (\si{\pascal}) \\
        $Pr$ & Prandtl number \\
        $Q$ & volumetric heat source (\si{\watt\per\cubic\metre}) \\
        $\dot{Q}$ & heat load (\si{\watt}) \\
        $q_{\mathrm{flux}}$ & prescribed heat flux (\si{\watt\per\square\metre}) \\
        $R_{\mathrm{hs}}$ & thermal resistance of the heat sink (\si{\kelvin\per\watt}) \\
        $R_{\min}$ & filter radius (\si{\mm}) \\
        $R_{\max}$ & maximum length scale (\si{\mm}) \\
        $R_v$ & kernel radius of the structure tensor (\si{\mm}) \\
        $Re$ & Reynolds number \\
        $r$ & refinement ratio \\
        $S_0$ & sensor sensitivity at \SI{20}{\celsius} (\si{\volt\square\metre\per\watt}) \\
        $s_2$ & anisotropy indicator \\
        $T$ & temperature (\si{\kelvin}) \\
        $t$ & fin thickness (\si{\mm}) \\
        $U$ & inlet velocity (\si{\metre\per\second}) \\
        $u$ & local velocity magnitude (\si{\metre\per\second}) \\
        $u_R$ & relative uncertainty of $R_{\mathrm{hs}}$ \\
        $V$ & volume of the computational domain (\si{\cubic\metre}) \\
        $V_f$ & solid volume fraction \\
        $x, y, z$ & Cartesian coordinates (\si{\mm}) \\
        $y^+$ & dimensionless wall distance \\
      \end{tabular}
    \end{minipage}\hfill
    \begin{minipage}[t]{0.30\linewidth}
      \begin{tabular}[t]{@{}p{0.17\linewidth}>{\raggedright\arraybackslash}p{0.80\linewidth}@{}}
        \nomhead{Greek symbols}
        $\beta$ & projection slope \\
        $\Gamma_q$ & heat flux boundary \\
        $\delta$ & edge margin (\si{\mm}) \\
        $\theta$, $\theta_g$ & density variable, gated density \\
        $\lambda_{\mathrm{mid}}$ & middle eigenvalue of $M_{ij}$ \\
        $\mu$ & dynamic viscosity (\si{\pascal\second}) \\
        $\rho$ & density (\si{\kilogram\per\cubic\metre}) \\
        $\phi$ & quantity of interest of the GCI \\
        $\psi$ & auxiliary field of the 2D constraint \\
        $\omega$ & specific dissipation rate (\si{\per\second}) \\
        $\Omega$ & design domain \\[3pt]
        \nomhead{Subscripts}
        base & bottom face of the base plate \\
        CAD & calculated from the CAD volume \\
        in & inlet \\
        meas & measured \\
        s & heat flux sensor \\
        $\infty$ & ambient \\
        min/max & void/solid \\
        1, 2, 3 & fine, medium, coarse mesh \\[3pt]
      \end{tabular}
    \end{minipage}\par\medskip
    \textbf{Abbreviations}\par\smallskip
    \begin{tabular}[t]{@{}l@{\ }l@{\qquad}l@{\ }l@{\qquad}l@{\ }l@{}}
      2D, 3D & two-, three-dimensional & MMA & method of moving asymptotes & RF & rectangular plate fin \\
      AI & artificial intelligence & NSGA-II & non-dominated sorting genetic algorithm & SIMP & solid isotropic material with penalization \\
      CAD & computer-aided design & PDE & partial differential equation & SST & shear stress transport \\
      CFD & computational fluid dynamics & PF & pin fin & TO & topology optimization \\
      CHT & conjugate heat transfer & PINN & physics-informed neural network & -R, -C & with length-scale constraint, convective sink \\
      GCI & grid convergence index & PLA & polylactic acid & & \\
      GPU & graphics processing unit & RANS & Reynolds-averaged Navier--Stokes & & \\
    \end{tabular}
  \end{minipage}}
\end{table*}

%% file: Fig1_benchmarks.tex
\begin{figure}[htbp]
  \centering
  \begin{subfigure}[b]{\linewidth}
    \centering
    \resizebox{\linewidth}{!}{%
    \begin{tikzpicture}[x=1mm,y=1mm,>=stealth]
    \draw[thin,black] (0,0) rectangle (40,40);
    \foreach \cy in {3.755,14.585,25.415,36.245} {
      \draw[black,thin,pattern=north east lines,pattern color=black!25] (2,{\cy-1.755}) rectangle (38,{\cy+1.755});
    }
    \draw[black,thin] (0,40.8) -- (0,44.5);
    \draw[black,thin] (40,40.8) -- (40,44.5);
    \draw[<->,black,thin] (0,44) -- (40,44);
    \node[black,anchor=south] at (20,44) {\footnotesize $L=\SI{40}{\mm}$};
    \draw[black,thin] (2,33.69) -- (2,31);
    \draw[black,thin] (38,33.69) -- (38,31);
    \draw[<->,black,thin] (2,32) -- (38,32);
    \node[black,anchor=north] at (20,32) {\footnotesize $\ell=\SI{36}{\mm}$};
    \draw[black,thin] (-0.8,0) -- (-4,0);
    \draw[black,thin] (-0.8,2) -- (-4,2);
    \draw[<->,black,thin] (-3,0) -- (-3,2);
    \node[black,anchor=east] at (-4,1) {\footnotesize $\delta$};
    \draw[<->,black,thick] (20,2) -- (20,5.51);
    \node[black,anchor=west] at (21,3.75) {\footnotesize $t$};
    \draw[<->,black,thin] (10,3.755) -- (10,14.585);
    \node[black,anchor=east] at (9.5,9.17) {\footnotesize $p$};
    \begin{scope}[xshift=54mm]
    \draw[thin,black] (0,0) rectangle (40,40);
    \foreach \cx in {5.17,15.06,24.95,34.84} {
      \foreach \cy in {5.17,15.06,24.95,34.84} {
        \draw[black,thin,pattern=north east lines,pattern color=black!25] (\cx,\cy) circle (3.17);
      }
    }
    \draw[black,thin] (0,40.8) -- (0,44.5);
    \draw[black,thin] (40,40.8) -- (40,44.5);
    \draw[<->,black,thin] (0,44) -- (40,44);
    \node[black,anchor=south] at (20,44) {\footnotesize $L=\SI{40}{\mm}$};
    \draw[black,thin] (-0.8,0) -- (-4,0);
    \draw[black,thin] (-0.8,2) -- (-4,2);
    \draw[<->,black,thin] (-3,0) -- (-3,2);
    \node[black,anchor=east] at (-4,1) {\footnotesize $\delta$};
    \draw[<->,black,thick] (2,5.17) -- (8.34,5.17);
    \node[black,anchor=west] at (7.77,5.17) {\footnotesize $D$};
    \draw[<->,black,thin] (5.17,15.06) -- (15.06,15.06);
    \node[black,anchor=north] at (10.1,15.06) {\footnotesize $p$};
    \end{scope}
    \end{tikzpicture}%
    }
    \caption{Design parameters}
    \label{fig:benchmark_params}
  \end{subfigure}\\[6pt]
  \begin{subfigure}[b]{\linewidth}
    \centering
    \begin{minipage}[t]{0.23\linewidth}\centering
      \includegraphics[width=\linewidth]{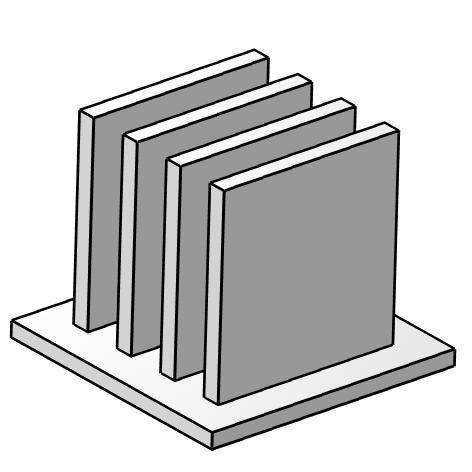}\par\footnotesize RF-4
    \end{minipage}\hfill
    \begin{minipage}[t]{0.23\linewidth}\centering
      \includegraphics[width=\linewidth]{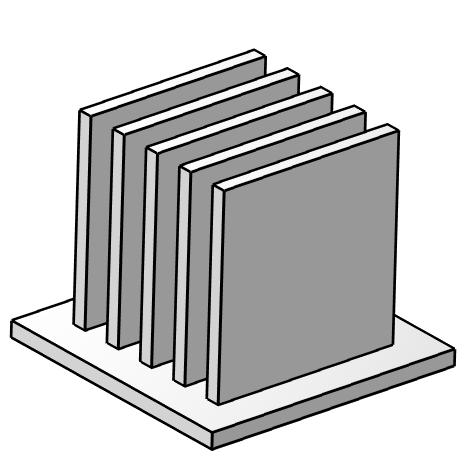}\par\footnotesize RF-5
    \end{minipage}\hfill
    \begin{minipage}[t]{0.23\linewidth}\centering
      \includegraphics[width=\linewidth]{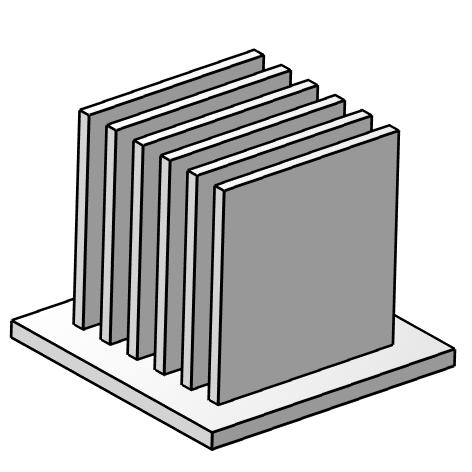}\par\footnotesize RF-6
    \end{minipage}\hfill
    \begin{minipage}[t]{0.23\linewidth}\centering
      \includegraphics[width=\linewidth]{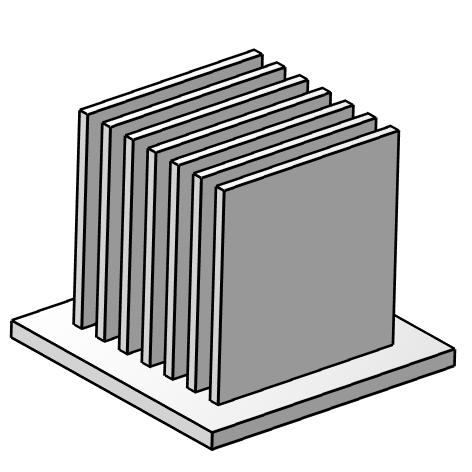}\par\footnotesize RF-7
    \end{minipage}\\[4pt]
    \begin{minipage}[t]{0.23\linewidth}\centering
      \includegraphics[width=\linewidth]{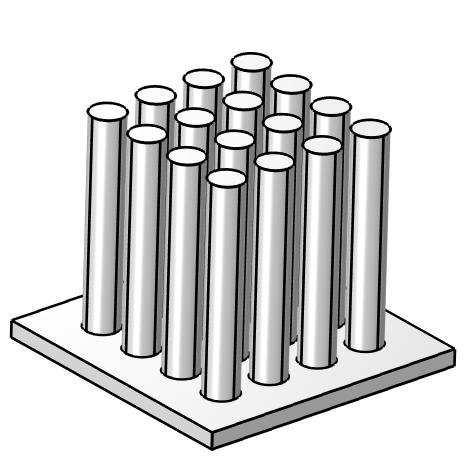}\par\footnotesize PF-4
    \end{minipage}\hfill
    \begin{minipage}[t]{0.23\linewidth}\centering
      \includegraphics[width=\linewidth]{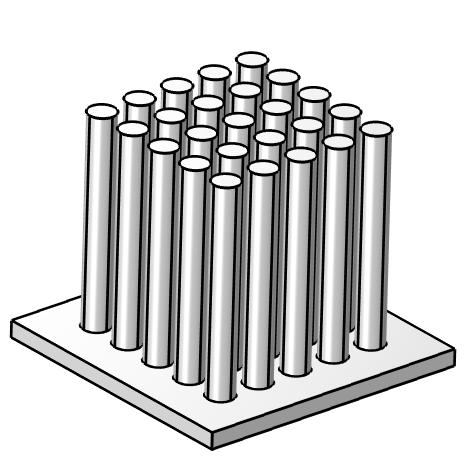}\par\footnotesize PF-5
    \end{minipage}\hfill
    \begin{minipage}[t]{0.23\linewidth}\centering
      \includegraphics[width=\linewidth]{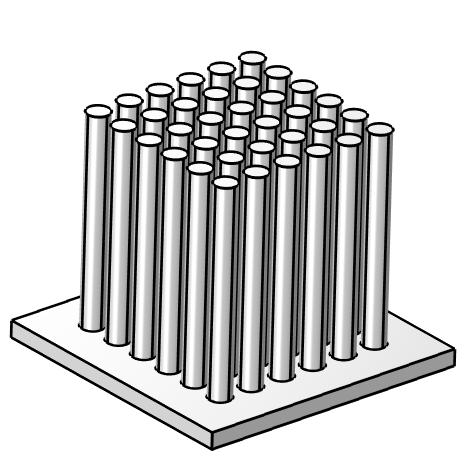}\par\footnotesize PF-6
    \end{minipage}\hfill
    \begin{minipage}[t]{0.23\linewidth}\centering
      \includegraphics[width=\linewidth]{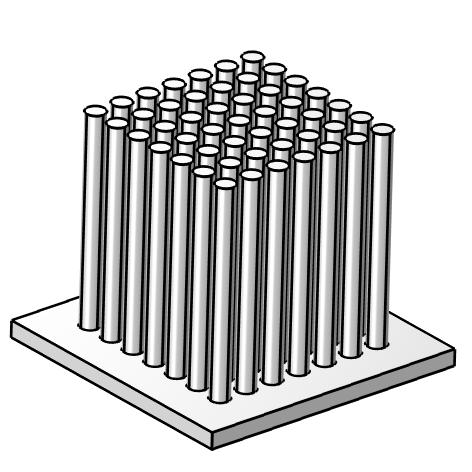}\par\footnotesize PF-7
    \end{minipage}
    \caption{Benchmark variants}
    \label{fig:benchmark_variants}
  \end{subfigure}
  \caption{Benchmark heat sinks: (a) design parameters of the plate fin (RF) and pin fin (PF) geometries, shown for $N=4$, and (b) all variants with $N=4$ to 7.}
  \label{fig:benchmark_geometries}
\end{figure}

%% file: Fig2_TOgeometries.tex
\begin{figure}[htbp]
  \centering
  \begin{subfigure}[b]{0.48\linewidth}
    \centering
    \begin{tikzpicture}[scale=1.0,>=stealth]
    \draw[step=0.1875,gray!45,thin] (0,0) grid (3,3);
    \draw[thick] (0,0) rectangle (3,3);
    \draw[line width=2pt] (0,0) -- (3,0);
    \node[align=center] at (1.5,1.5) {\footnotesize heat source $Q$};
    \node[font=\footnotesize] at (0.25,2.75) {$\Omega$};
    \node[below] at (1.5,-0.15) {\footnotesize $T=0$};
    \end{tikzpicture}
    \caption{Pure conduction}
    \label{fig:bc-pureconduction}
  \end{subfigure}\hfill
  \begin{subfigure}[b]{0.48\linewidth}
    \centering
    \begin{tikzpicture}[scale=1.0,>=stealth]
    \draw[step=0.1875,gray!45,thin] (0,0) grid (3,3);
    \draw[thick] (0,0) rectangle (3,3);
    \draw[line width=2pt] (0,0) -- (3,0);
    \node[align=center] at (1.5,1.5) {\footnotesize heat sink\\[1pt]$h_{\mathrm{vol}}(T-T_\infty)$};
    \node[font=\footnotesize] at (0.25,2.75) {$\Omega$};
    \node[below] at (1.5,-0.15) {\footnotesize $q_{\mathrm{flux}}$};
    \node[font=\scriptsize] at (0.25,-0.25) {$\Gamma_q$};
    \end{tikzpicture}
    \caption{Convection}
    \label{fig:bc-convection}
  \end{subfigure}\\[6pt]
  \begin{subfigure}[b]{\linewidth}
    \centering
    \begin{minipage}[t]{0.31\linewidth}\centering
      \includegraphics[width=0.85\linewidth]{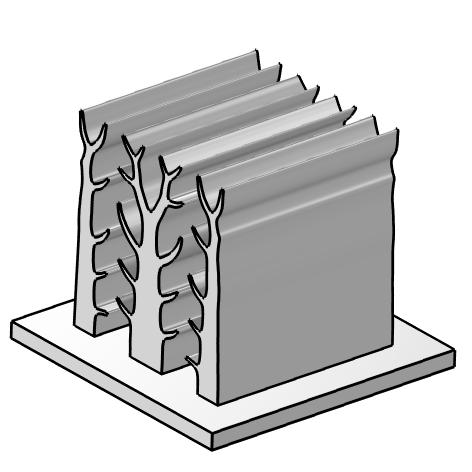}\par\footnotesize TO-2D
    \end{minipage}\hfill
    \begin{minipage}[t]{0.31\linewidth}\centering
      \includegraphics[width=0.85\linewidth]{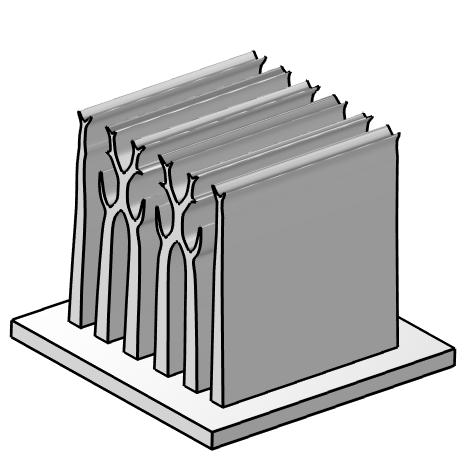}\par\footnotesize TO-2DR
    \end{minipage}\hfill
    \begin{minipage}[t]{0.31\linewidth}\centering
      \includegraphics[width=0.85\linewidth]{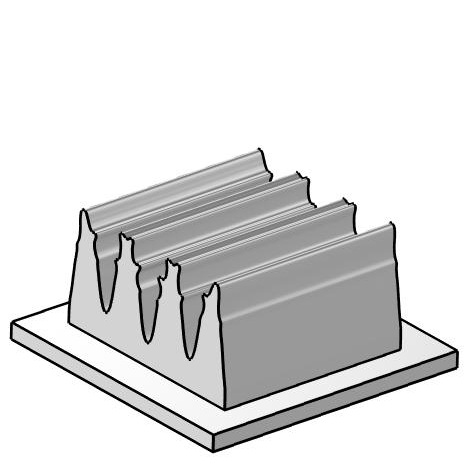}\par\footnotesize TO-2DC
    \end{minipage}\\[4pt]
    \begin{minipage}[t]{0.31\linewidth}\centering
      \includegraphics[width=0.85\linewidth]{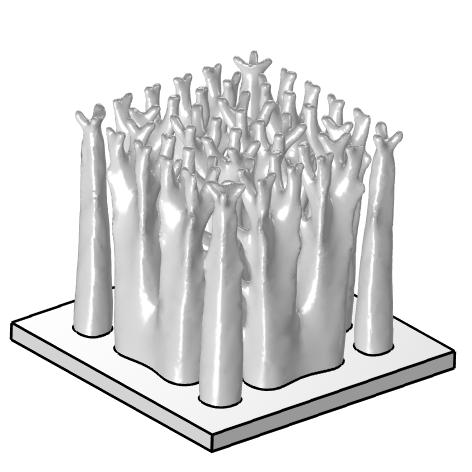}\par\footnotesize TO-3D
    \end{minipage}\hfill
    \begin{minipage}[t]{0.31\linewidth}\centering
      \includegraphics[width=0.85\linewidth]{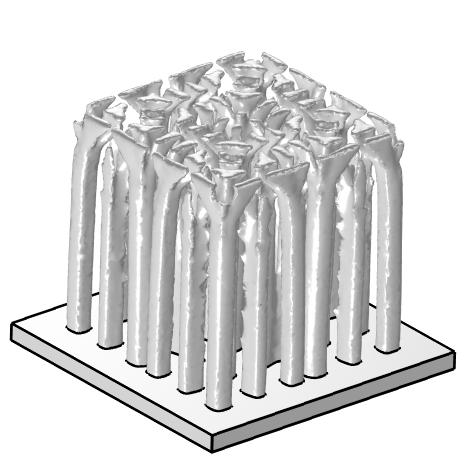}\par\footnotesize TO-3DR
    \end{minipage}\hfill
    \begin{minipage}[t]{0.31\linewidth}\centering
      \includegraphics[width=0.85\linewidth]{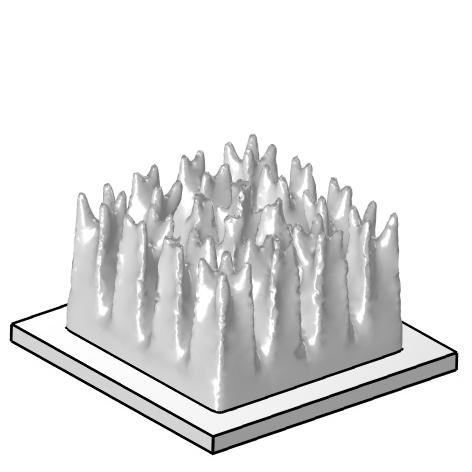}\par\footnotesize TO-3DC
    \end{minipage}
    \caption{Resulting TO geometries}
    \label{fig:bc-geoms}
  \end{subfigure}
  \caption{TO setups: boundary conditions of (a) pure conduction and (b) convection, shown in 2D, and (c) the resulting TO geometries.}
  \label{fig:bc-cases}
\end{figure}

%% file: Fig3_compdomain.tex
\begin{figure}[htbp]
  \centering
  \begin{tikzpicture}[
      declare function={
        px(\a,\b,\c) = 0.055 + 0.00315*\a - 0.0011*\b;
        py(\a,\b,\c) = 0.0014667*\a + 0.0041*\b + 0.009125*\c;
      }]
    \node[anchor=south west,inner sep=0] (img) at (0,0) {\includegraphics[width=0.93\linewidth]{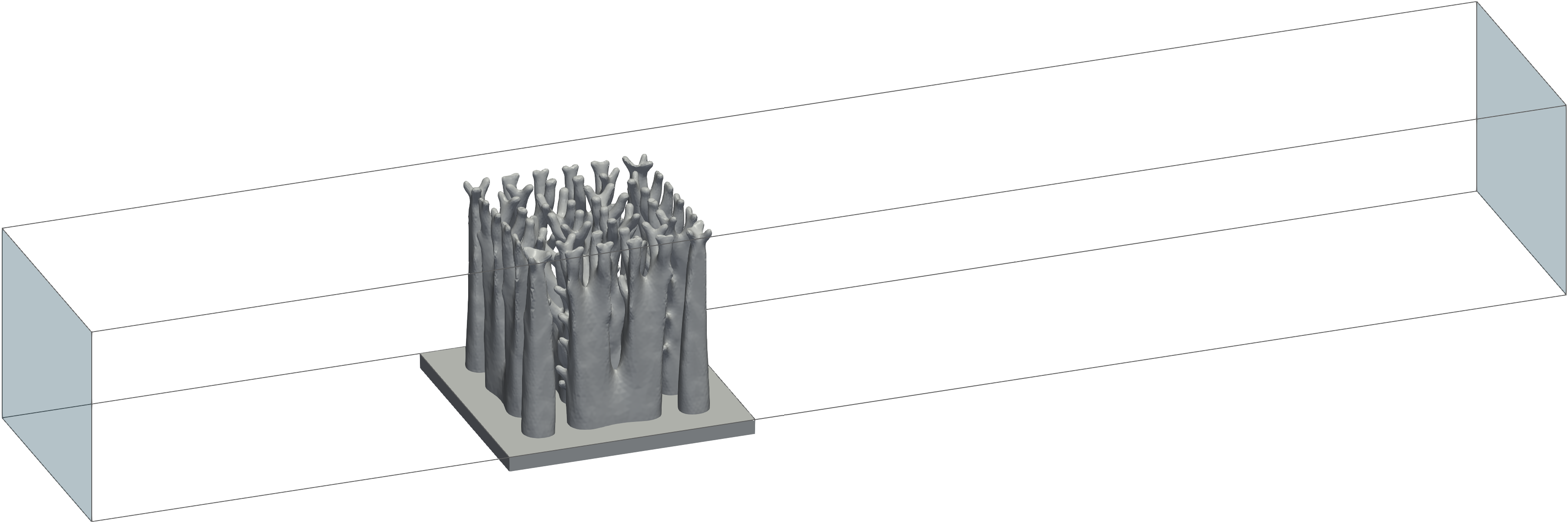}};
    \begin{scope}[x={(img.south east)},y={(img.north west)}]
      \newcommand{\cc}[3]{({px(#1,#2,#3)},{py(#1,#2,#3)})}
            \def\dA{18}   
      \def\dB{30}   

      \node[font=\footnotesize,anchor=south west] at (0,0.60) {Inlet};
      \node[font=\footnotesize,anchor=east,fill=white,inner sep=1pt,align=center] at \cc{290}{50}{20} {Outlet\\$p=0$};
      
      \draw[-stealth,thick] \cc{5}{25}{20} -- \cc{35}{25}{20} node[midway,sloped,above,font=\footnotesize] {$U,\,T_{\mathrm{in}}$};

      \foreach \s in {95,110,125}
        \draw[-stealth,thick,rwrot] \cc{\s}{0}{-11} -- \cc{\s}{0}{-4};
      \foreach \w in {15,30,45}
        \draw[-stealth,thick,rwrot] \cc{85}{\w}{-11} -- \cc{85}{\w}{-4};
      \node[font=\footnotesize,text=rwrot,anchor=west] at \cc{132}{1}{-8} {$\dot{Q}$};

      \draw[very thin] \cc{0}{0}{-1}   -- \cc{0}{0}{-\dB-2};
      \draw[very thin] \cc{85}{0}{-4}  -- \cc{85}{0}{-\dA-2};
      \draw[very thin] \cc{135}{0}{-4} -- \cc{135}{0}{-\dA-2};
      \draw[very thin] \cc{300}{0}{-1} -- \cc{300}{0}{-\dB-2};

      \tikzset{dimlabel/.style={midway,sloped,font=\footnotesize,inner sep=2.4pt}}
      \draw[stealth-stealth,thin] \cc{0}{0}{-\dA}   -- \cc{85}{0}{-\dA}  node[dimlabel,above] {85};
      \draw[stealth-stealth,thin] \cc{85}{0}{-\dA}  -- \cc{135}{0}{-\dA} node[dimlabel,below] {50};
      \draw[stealth-stealth,thin] \cc{0}{0}{-\dB}   -- \cc{300}{0}{-\dB} node[dimlabel,below] {300};

      \def\dC{10}   
      \draw[very thin] \cc{-1}{0}{0}   -- \cc{-\dC-2}{0}{0};
      \draw[very thin] \cc{-1}{50}{0}  -- \cc{-\dC-2}{50}{0};
      \draw[very thin] \cc{-1}{50}{40} -- \cc{-\dC-2}{50}{40};
      \draw[stealth-stealth,thin] \cc{-\dC}{0}{0}  -- \cc{-\dC}{50}{0}  node[dimlabel,below] {50};
      \draw[stealth-stealth,thin] \cc{-\dC}{50}{0} -- \cc{-\dC}{50}{40} node[dimlabel,above] {40};

      \def\aL{18}   
      \def\aX{1.3}   
      \draw[-stealth,thick,rwrot]   \cc{\aX}{0}{0} -- \cc{\aX+\aL}{0}{0} node[anchor=north,font=\footnotesize] {$x$};
      \draw[-stealth,thick,faublau] \cc{\aX}{0}{0} -- \cc{\aX}{\aL}{0}   node[anchor=east,font=\footnotesize]  {$y$};
      \draw[-stealth,thick,natdunkelgrün] \cc{\aX}{0}{0} -- \cc{\aX}{0}{\aL}   node[anchor=west,font=\footnotesize]  {$z$};
    \end{scope}
  \end{tikzpicture}
    \caption{Computational domain for the TO-3D heat sink, with inlet velocity $U$ and temperature $T_{\mathrm{in}}$, outlet gauge pressure $p$, and heat load $\dot{Q}$ at the base plate. Dimensions in mm.}
  \label{fig:domain}
\end{figure}

%% file: Table1_materialproperties.tex
\begin{table}[htbp]
  \centering
  \caption{Material properties used in the CHT simulations.}
  \label{tab:properties}
  \small
  \renewcommand{\arraystretch}{1.2}
  \begin{tabular}{lcc}
    \toprule
    \textbf{Property} & \textbf{Air} & \textbf{AlSi12} \\
    \midrule
    Density $\rho$ (\si{\kilogram\per\cubic\metre})                       & 1.204        & 2650 \\
    Specific heat capacity $c_p$ (\si{\joule\per\kilogram\per\kelvin})       & 1005         & 880  \\
    Thermal conductivity $k$ (\si{\watt\per\metre\per\kelvin})            & 0.0255       & 130  \\
    Dynamic viscosity $\mu$ (\si{\pascal\second})                & \num{1.8e-5} & --   \\
    Prandtl number $Pr$                                & 0.71         & --   \\
    \bottomrule
  \end{tabular}
\end{table}

%% file: Fig5_experimentalsetup.tex
\begin{figure*}[t]
  \centering
  \begin{subfigure}[b]{0.72\textwidth}
    \centering
    \begin{tikzpicture}[remember picture,x=0.18mm,y=0.18mm,>=stealth,
        wall/.style={thick,black},
        joint/.style={very thin,black},
        screen/.style={thick,densely dotted,faublau},
        lbl/.style={font=\scriptsize,inner sep=1pt},
        dim/.style={stealth-stealth,very thin},
        ext/.style={very thin}]

      \def\bx{-28} \def\by{-23.5}
      \draw[wall] (0,16.5) -- (\bx,16.5)
        -- plot[domain=90:360,samples=60,variable=\a]
           ({\bx+(40-20*(\a-90)/270)*cos(\a)},{\by+(40-22*(\a-90)/270)*sin(\a)})
        -- (0,-16.5);
      \draw[thick] (\bx,\by) circle (16);
      \draw[thin] (\bx,\by) circle (7);
      \foreach \a in {0,18,...,342} \draw[thin] ({\bx+7*cos(\a)},{\by+7*sin(\a)}) -- ({\bx+16*cos(\a)},{\by+16*sin(\a)});
      \node[lbl,anchor=south] at (\bx,19) {Blower};

      \fill[faublau012] (342,-20) rectangle (642,20);
      \foreach \ya/\yb in {20/32,-40/-20}
        \draw[very thin,pattern=crosshatch dots,pattern color=schwarz037] (342,\ya) rectangle (642,\yb);

      \foreach \s in {1,-1} {
        \draw[wall] (1,\s*16.5) -- (89,\s*40) -- (212,\s*40)
          -- plot[domain=0:1,samples=40,variable=\t]
             ({212+100*\t},{\s*(40-20*(10*\t^3-15*\t^4+6*\t^5))});
      }
      \draw[wall] (312,20) -- (642,20);
      \draw[wall] (312,-20) -- (427,-20);
      \draw[wall] (477,-20) -- (642,-20);

      \foreach \x/\h in {212/40,312/20,342/20,642/20} \draw[joint] (\x,-\h) -- (\x,\h);

      \draw[screen] (0.5,-14) -- (0.5,14);
      \foreach \x in {89.5,166.5,189.5} \draw[screen] (\x,-37) -- (\x,37);

      \draw[thin] (112,-40) rectangle (144,40);
      \foreach \y in {-35.5,-31,...,36} \draw[very thin] (112,\y) -- (144,\y);

      \draw[thin,fill=schwarz012] (427,-23) rectangle (477,-20);
      \foreach \xc in {437.17,447.06,456.95,466.84} \draw[thin,fill=schwarz012] (\xc-3.17,-20) rectangle (\xc+3.17,18);
      \draw[thin,fill=schwarz037] (427,-31) rectangle (477,-23);

      \draw[thick] (327,30) -- (327,0);
      \fill (327,0) circle (1.8);

      \draw[-stealth,thick,faublau] (370,0) -- (400,0) node[midway,above,lbl,text=faublau] {Flow};

      \draw[rwrot,thick] (419,-44) rectangle (485,-14);
      \coordinate (stackTR) at (485,-14);
      \coordinate (stackBR) at (485,-44);

      \node[lbl,anchor=south] (lS1) at (25,62) {Screens};
      \foreach \x/\yy in {0.5/14,89.5/37} \draw[very thin] (lS1.south) -- (\x,\yy);
      \node[lbl,anchor=north] (lD) at (45,-42) {Diffuser};
      \draw[very thin] (lD.north) -- (45,-28);
      \node[lbl,anchor=south] (lH) at (118,62) {Honeycomb};
      \draw[very thin] (lH.south) -- (128,40);
      \node[lbl,anchor=south] (lS2) at (192,62) {Screens};
      \foreach \x in {166.5,189.5} \draw[very thin] (lS2.south) -- (\x,37);
      \node[lbl,anchor=south] (lC) at (262,62) {Contraction};
      \draw[very thin] (lC.south) -- (262,32);
      \node[lbl,anchor=south] (lW) at (327,62) {Hot-wire};
      \draw[very thin] (lW.south) -- (327,30);
      \node[lbl,anchor=south] (lHS) at (452,62) {Heat sink};
      \draw[very thin] (lHS.south) -- (447,13);
      \node[lbl] at (552,-7) {Test section};
      \node[lbl,anchor=south] (lI) at (590,62) {Insulation};
      \draw[very thin] (lI.south) -- (590,26);

      \def\yd{-62}
      \foreach \x in {1,89,112,144,166,189,212,312,342,642} \draw[ext] (\x,-44) -- (\x,\yd-4);
      \draw[dim] (1,\yd) -- (89,\yd) node[midway,below,lbl] {88};
      \foreach \a/\b/\l in {89/112/23,112/144/32,144/166/22,166/189/23,189/212/23}
        \draw[dim] (\a,\yd) -- (\b,\yd) node[midway,below,lbl] {\l};
      \draw[dim] (212,\yd) -- (312,\yd) node[midway,below,lbl] {100};
      \draw[dim] (312,\yd) -- (342,\yd) node[midway,below,lbl] {30};
      \draw[dim] (342,\yd) -- (642,\yd) node[midway,below,lbl] {300};

      \draw[dim] (616,-20) -- (616,20) node[midway,left,lbl] {40};
      \draw[dim] (96,-40) -- (96,40) node[pos=0.5,below,sloped,lbl] {80};
      \draw[dim] (8,-14.5) -- (8,14.5);
      \node[lbl,anchor=west] at (9,0) {33};
    \end{tikzpicture}
    \caption{Wind tunnel flow passage}
    \label{fig:rig-schematic}
  \end{subfigure}\hfill
  \begin{subfigure}[b]{0.26\textwidth}
    \centering
    \begin{tikzpicture}[remember picture,x=0.34mm,y=1.3mm,
        lbl/.style={font=\scriptsize,inner sep=1pt},
        lead/.style={very thin}]
      \draw[very thin,pattern=crosshatch dots,pattern color=schwarz037] (-4,-11.5) rectangle (54,0);
      \draw[thin,fill=rwrot!60] (0,-10) rectangle (50,-8.5);
      \draw[thin,fill=schwarz037] (0,-8.5) rectangle (50,-5.5);
      \draw[thin,fill=faublau!70] (0,-5.5) rectangle (50,-4);
      \draw[thin,fill=schwarz037] (0,-4) rectangle (50,0);
      \draw[thin,fill=schwarz012] (0,0) rectangle (50,3.5);
      \foreach \xc in {10.17,20.06,29.95,39.84} {
        \fill[schwarz012] (\xc-3.17,3.5) rectangle (\xc+3.17,6.5);
        \draw[thin] (\xc-3.17,6.5) -- (\xc-3.17,3.5) -- (\xc+3.17,3.5) -- (\xc+3.17,6.5);
      }
      \fill[rwrot] (25,-4.75) circle (0.45mm);
      \foreach \yc/\t in {1.75/Heat sink base plate,-2/Al plate,-7/Intermediate plate}
        \node[font=\tiny,inner sep=0pt] at (25,\yc) {\t};
      \foreach \yl/\xa/\ya/\t in {-4.75/50/-4.75/FHF05,-8.5/50/-9.25/Heater,-11.5/54/-11/Insulation}
        \draw[lead] (\xa,\ya) -- (62,\yl) node[lbl,anchor=west] {\t};
      \draw[lead,rwrot] (25,-4.75) -- (-8,-4.75) node[lbl,anchor=east,text=rwrot] {$T_{\mathrm{base}}$};
      \draw[rwrot,thick] (-24,-13) rectangle (58,8);
      \coordinate (stackTL) at (-24,8);
      \coordinate (stackBL) at (-24,-13);
    \end{tikzpicture}
    \caption{Layer stack (not to scale)}
    \label{fig:rig-stack}
  \end{subfigure}
  \begin{tikzpicture}[remember picture,overlay]
    \draw[rwrot,thin,dashed] (stackTR) -- (stackTL);
    \draw[rwrot,thin,dashed] (stackBR) -- (stackBL);
  \end{tikzpicture}
  \par\bigskip
  \begin{subfigure}[b]{0.72\textwidth}
    \centering
    \begin{tikzpicture}[
        lbl/.style={font=\scriptsize,inner sep=1pt},
        lead/.style={draw=black,line width=0.25pt,double=white,double distance=0.5pt}]
      \node[anchor=south west,inner sep=0] (img) at (0,0) {\includegraphics[width=\linewidth]{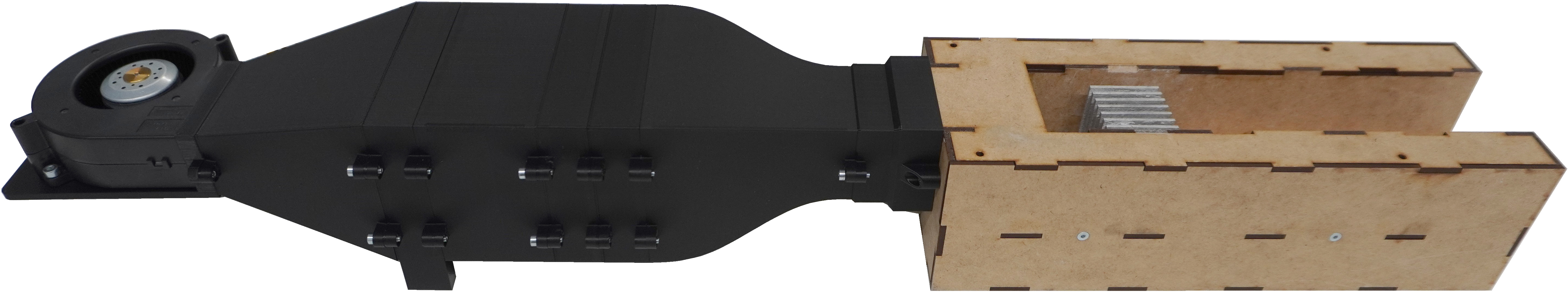}};
      \begin{scope}[x={(img.south east)},y={(img.north west)}]
        \foreach \lx/\ly/\tx/\ty/\t in {
            0.085/1.15/0.085/0.75/Blower,
            0.34/1.15/0.34/0.75/Settling chamber,
            0.565/1.15/0.565/0.62/Extension,
            0.72/1.15/0.715/0.62/Heat sink,
            0.19/-0.15/0.19/0.55/Diffuser,
            0.48/-0.15/0.48/0.55/Contraction,
            0.80/-0.15/0.80/0.25/Test section} {
          \draw[lead] (\tx,\ty) -- (\lx,\ly);
          \node[lbl,anchor={\ifdim\ly pt>0.5pt south\else north\fi}] at (\lx,\ly) {\t};
          \fill[white,draw=black,very thin] (\tx,\ty) circle (0.6pt);
        }
      \end{scope}
    \end{tikzpicture}
    \caption{Wind tunnel, top cover of the test section removed}
    \label{fig:rig-photo}
  \end{subfigure}\hfill
  \begin{subfigure}[b]{0.26\textwidth}
    \centering
    \begin{tikzpicture}[
        lbl/.style={font=\scriptsize,inner sep=1pt,fill=white,fill opacity=0.85,text opacity=1,rounded corners=1pt},
        lead/.style={draw=black,line width=0.25pt,double=white,double distance=0.5pt}]
      \node[anchor=south west,inner sep=0] (img) at (0,0) {\includegraphics[width=\linewidth]{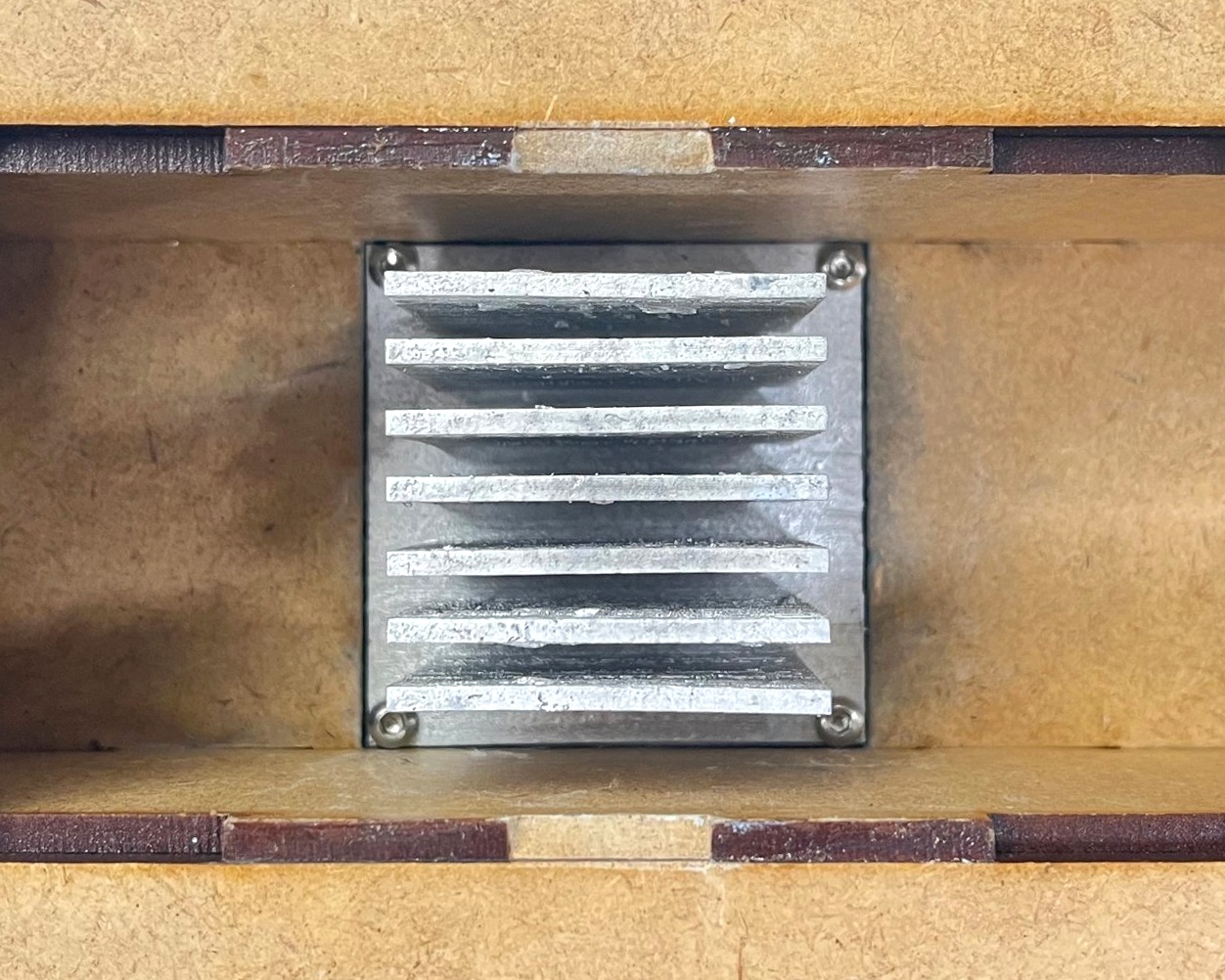}};
      \begin{scope}[x={(img.south east)},y={(img.north west)}]
        \draw[-stealth,very thick,faublau] (0.04,0.50) -- (0.24,0.50) node[midway,above,font=\scriptsize,text=faublau] {Flow};
        \draw[lead] (0.686,0.729) -- (0.86,0.86) node[lbl,anchor=south] {M3 screw};
        \draw[lead] (0.690,0.40) -- (0.86,0.30) node[lbl,anchor=north] {Base plate};
        \foreach \tx/\ty in {0.686/0.729,0.690/0.40} \fill[white,draw=black,very thin] (\tx,\ty) circle (0.6pt);
      \end{scope}
    \end{tikzpicture}
    \caption{Clamped heat sink, top view}
    \label{fig:rig-heatsink}
  \end{subfigure}
  \caption{Experimental setup: (a) schematic of the wind tunnel flow passage (dimensions in mm), (b) layer stack below the heat sink, (c) photograph of the wind tunnel, and (d) RF-7 heat sink fastened in the test section.}
  \label{fig:experimentalsetup}
\end{figure*}

%% file: Table2_masses.tex
\begin{table}[htbp]
  \centering
  \caption{Solid volume fraction $V_f$ of the CAD geometries, mass $m_{\mathrm{CAD}}$ calculated from the CAD volume, measured mass $m_{\mathrm{meas}}$, and deviation of the cast specimens.}
  \label{tab:masses}
  \footnotesize
  \setlength{\tabcolsep}{0pt}
  \begin{tabular*}{\columnwidth}{@{\extracolsep{\fill}} l cccc}
    \toprule
    Design & $V_f$ & $m_{\mathrm{CAD}}$ (\si{\gram}) & $m_{\mathrm{meas}}$ (\si{\gram}) & Deviation (\si{\percent}) \\
    \midrule
    RF-7   & 0.300 & 70.48 & 64.30 & $-8.8$  \\
    PF-7   & 0.299 & 70.35 & 65.29 & $-7.2$  \\
    TO-2D  & 0.298 & 70.21 & 63.52 & $-9.5$  \\
    TO-2DR & 0.298 & 70.19 & 63.02 & $-10.2$ \\
    TO-2DC & 0.298 & 70.16 & 63.10 & $-10.1$ \\
    TO-3D  & 0.293 & 69.37 & 65.24 & $-6.0$  \\
    TO-3DR & 0.217 & 56.36 & 54.50 & $-3.3$  \\
    TO-3DC & 0.288 & 68.48 & 62.76 & $-8.4$  \\
    \bottomrule
  \end{tabular*}
\end{table}

%% file: Table3_gci.tex
\begin{table}[htbp]
  \centering
  \caption{Grid convergence of the thermal resistance $R_{\mathrm{hs}}$: number of cells $N_\mathrm{c}$ and $R_{\mathrm{hs}}$ on the coarse, medium, and fine meshes, order of accuracy $p$, and $\mathrm{GCI}_{\mathrm{fine}}$.}
  \label{tab:gci}
  \footnotesize
  \setlength{\tabcolsep}{0pt}
  \begin{tabular*}{\columnwidth}{@{\extracolsep{\fill}} l ccc ccc cc}
    \toprule
    & \multicolumn{3}{c}{$N_\mathrm{c}$ ($10^6$)} & \multicolumn{3}{c}{$R_{\mathrm{hs}}$ (\si{\kelvin\per\watt})} & & \\
    \cmidrule(lr){2-4} \cmidrule(lr){5-7}
    Design & C & M & F & C & M & F & $p$ & GCI \\
    \midrule
    RF-4 & 2.87 & 5.75 & 11.70 & 1.481 & 1.480 & 1.477 & 2\textsuperscript{a} & 0.9 \\
    RF-5 & 3.33 & 6.76 & 13.66 & 1.280 & 1.294 & 1.302 & 2.31 & 1.1 \\
    RF-6 & 3.75 & 7.62 & 15.57 & 1.130 & 1.148 & 1.159 & 2.01 & 1.9 \\
    RF-7 & 4.14 & 8.48 & 17.41 & 1.015 & 1.029 & 1.043 & 2\textsuperscript{a} & 6.5 \\
    PF-4 & 2.84 & 5.75 & 11.76 & 1.061 & 1.074 & 1.089 & 2\textsuperscript{a} & 6.8 \\
    PF-5 & 3.28 & 6.66 & 13.82 & 0.907 & 0.927 & 0.937 & 2.40 & 1.8 \\
    PF-6 & 3.70 & 7.53 & 15.67 & 0.792 & 0.821 & 0.836 & 2.63 & 2.5 \\
    PF-7 & 4.05 & 8.34 & 17.37 & 0.713 & 0.742 & 0.760 & 1.96 & 4.8 \\
    TO-2D & 3.64 & 7.22 & 14.59 & 1.147 & 1.189 & 1.212 & 2.59 & 2.8 \\
    TO-2DR & 4.08 & 8.17 & 16.65 & 1.035 & 1.055 & 1.020 & 2\textsuperscript{a} & 16.9 \\
    TO-2DC & 1.69 & 3.33 & 6.72 & 2.482 & 2.531 & 2.545 & 2\textsuperscript{a} & 2.8 \\
    TO-3D & 3.46 & 6.72 & 13.47 & 0.842 & 0.844 & 0.845 & 2\textsuperscript{a} & 0.7 \\
    TO-3DR & 4.42 & 8.45 & 16.68 & 0.860 & 0.868 & 0.873 & 1.53 & 2.0 \\
    TO-3DC & 2.25 & 4.38 & 8.77 & 1.795 & 1.799 & 1.790 & 2\textsuperscript{a} & 2.7 \\
    \bottomrule
  \end{tabular*}
  \par\smallskip
  \parbox{\columnwidth}{\footnotesize C, M, F: coarse, medium, and fine mesh. GCI: $\mathrm{GCI}_{\mathrm{fine}}$ in \si{\percent}. \\
  \textsuperscript{a}\,$p$ could not be calculated or lies outside $1 \le p \le 3$. The order of accuracy $p = 2$ is used with $F_s = 3$.}
\end{table}

%% file: Fig7_performance.tex
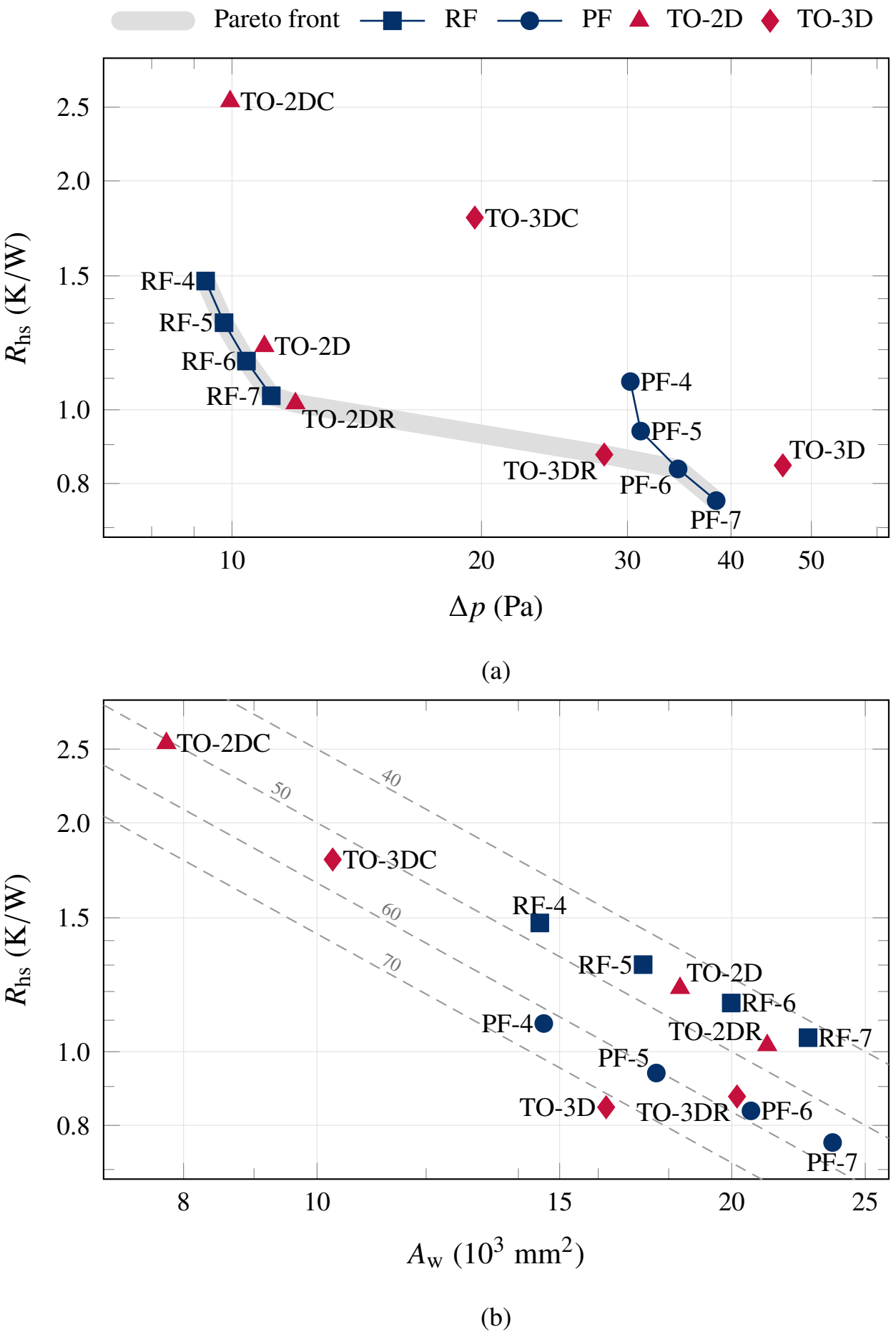
\begin{figure}[htbp]
  \centering
  \pgfplotstableread{Fig7_performance.dat}\perf
  \pgfplotsset{select rows/.style 2 args={restrict expr to domain={\thisrow{#1}}{#2:#2}, unbounded coords=discard}}
  \pgfplotsset{perfaxis/.style={width=0.82\linewidth, height=0.50\linewidth, scale only axis,
      ymin=0.68, ymax=2.9, ytick={0.8,1,1.5,2,2.5}, yticklabels={0.8,1.0,1.5,2.0,2.5},
      minor tick num=0, minor ytick={0.7,0.9,1.1,1.2,1.3,1.4},
      ylabel={$R_{\mathrm{hs}}$ (\si{\kelvin\per\watt})},
      tick label style={font=\scriptsize}, label style={font=\footnotesize},
      grid=major, major grid style={very thin,black!12}, tick align=inside},
    mk/.style={mark size=2.2pt, line width=0.5pt, mark options={solid}}}
  \tikzset{lbl/.style={font=\scriptsize, inner sep=2.5pt}}
  \begin{subfigure}[b]{\linewidth}
    \centering
    \begin{tikzpicture}[trim axis left, trim axis right]
      \begin{loglogaxis}[perfaxis,
          xmin=7, xmax=62, xtick={10,20,30,40,50}, xticklabels={10,20,30,40,50}, minor xtick={8,9,60},
          xlabel={$\Delta p$ (\si{\pascal})},
          legend columns=5, legend cell align=left,
          legend style={font=\scriptsize, draw=none, fill=none, at={(0.5,1.02)}, anchor=south, column sep=3pt}]
        \addplot[black!13, line width=5pt, line cap=round, line join=round, select rows={pareto}{1}] table[x=dp, y=Rhs] {\perf};
        \addlegendentry{Pareto front}
        \addplot[mk, faublau, mark=square*, select rows={group}{1}] table[x=dp, y=Rhs] {\perf};    \addlegendentry{RF}
        \addplot[mk, faublau, mark=*, select rows={group}{2}] table[x=dp, y=Rhs] {\perf};    \addlegendentry{PF}
        \addplot[mk, only marks, rwrot, mark=triangle*, mark size=2.6pt, select rows={group}{3}] table[x=dp, y=Rhs] {\perf};   \addlegendentry{TO-2D}
        \addplot[mk, only marks, rwrot, mark=diamond*, mark size=2.8pt, select rows={group}{4}] table[x=dp, y=Rhs] {\perf}; \addlegendentry{TO-3D}
        \node[lbl,anchor=east]  at (axis cs:9.29,1.4769) {RF-4};
        \node[lbl,anchor=east]  at (axis cs:9.78,1.3017) {RF-5};
        \node[lbl,anchor=east]  at (axis cs:10.41,1.1589) {RF-6};
        \node[lbl,anchor=east]  at (axis cs:11.15,1.0434) {RF-7};
        \node[lbl,anchor=west]  at (axis cs:30.24,1.0891) {PF-4};
        \node[lbl,anchor=west]  at (axis cs:31.13,0.9375) {PF-5};
        \node[lbl,anchor=north east,inner sep=1.5pt] at (axis cs:34.53,0.8360) {PF-6};
        \node[lbl,anchor=north] at (axis cs:38.39,0.7596) {PF-7};
        \node[lbl,anchor=west]  at (axis cs:10.94,1.2124) {TO-2D};
        \node[lbl,anchor=north west,inner sep=1.5pt] at (axis cs:11.93,1.0198) {TO-2DR};
        \node[lbl,anchor=west]  at (axis cs:9.95,2.5451) {TO-2DC};
        \node[lbl,anchor=south west,inner sep=1.5pt] at (axis cs:46.19,0.8452) {TO-3D};
        \node[lbl,anchor=north east,inner sep=1.5pt] at (axis cs:28.12,0.8732) {TO-3DR};
        \node[lbl,anchor=west]  at (axis cs:19.63,1.7896) {TO-3DC};
      \end{loglogaxis}
    \end{tikzpicture}
    \caption{}
    \label{fig:performance-dp}
  \end{subfigure}\\[2pt]
  \begin{subfigure}[b]{\linewidth}
    \centering
    \begin{tikzpicture}[trim axis left, trim axis right]
      \begin{loglogaxis}[perfaxis,
          xmin=7, xmax=26, xtick={8,10,15,20,25}, xticklabels={8,10,15,20,25}, minor xtick={7,9,12,14,16,18},
          xlabel={$A_{\mathrm{w}}$ ($10^3$~\si{\square\mm})}]
        \addplot[black!40, densely dashed, line width=0.4pt, domain=7:26, samples=2] {1000/(40*x)}
          node[pos=0.36, sloped, above, font=\tiny, text=black!55, inner sep=1pt] {40};
        \addplot[black!40, densely dashed, line width=0.4pt, domain=7:26, samples=2] {1000/(50*x)}
          node[pos=0.22, sloped, above, font=\tiny, text=black!55, inner sep=1pt] {50};
        \addplot[black!40, densely dashed, line width=0.4pt, domain=7:26, samples=2] {1000/(60*x)}
          node[pos=0.36, sloped, above, font=\tiny, text=black!55, inner sep=1pt] {60};
        \addplot[black!40, densely dashed, line width=0.4pt, domain=7:26, samples=2] {1000/(70*x)}
          node[pos=0.36, sloped, above, font=\tiny, text=black!55, inner sep=1pt] {70};
        \addplot[mk, only marks, faublau, mark=square*, select rows={group}{1}] table[x=A, y=Rhs] {\perf};
        \addplot[mk, only marks, faublau, mark=*, select rows={group}{2}] table[x=A, y=Rhs] {\perf};
        \addplot[mk, only marks, rwrot, mark=triangle*, mark size=2.6pt, select rows={group}{3}] table[x=A, y=Rhs] {\perf};
        \addplot[mk, only marks, rwrot, mark=diamond*, mark size=2.8pt, select rows={group}{4}] table[x=A, y=Rhs] {\perf};
        \node[lbl,anchor=south,inner sep=2pt] at (axis cs:14.511,1.4769) {RF-4};
        \node[lbl,anchor=east] at (axis cs:17.247,1.3017) {RF-5};
        \node[lbl,anchor=west] at (axis cs:19.983,1.1589) {RF-6};
        \node[lbl,anchor=west] at (axis cs:22.719,1.0434) {RF-7};
        \node[lbl,anchor=east]  at (axis cs:14.607,1.0891) {PF-4};
        \node[lbl,anchor=south east,inner sep=1.5pt] at (axis cs:17.632,0.9375) {PF-5};
        \node[lbl,anchor=west]  at (axis cs:20.651,0.8360) {PF-6};
        \node[lbl,anchor=north] at (axis cs:23.670,0.7596) {PF-7};
        \node[lbl,anchor=south west,inner sep=1.5pt] at (axis cs:18.345,1.2124) {TO-2D};
        \node[lbl,anchor=south east,inner sep=1pt] at (axis cs:21.220,1.0198) {TO-2DR};
        \node[lbl,anchor=west]  at (axis cs:7.776,2.5451) {TO-2DC};
        \node[lbl,anchor=east] at (axis cs:16.214,0.8452) {TO-3D};
        \node[lbl,anchor=north east,inner sep=1.5pt] at (axis cs:20.176,0.8732) {TO-3DR};
        \node[lbl,anchor=west]  at (axis cs:10.265,1.7896) {TO-3DC};
      \end{loglogaxis}
    \end{tikzpicture}
    \caption{}
    \label{fig:performance-area}
  \end{subfigure}
  \caption{Simulated thermal resistance $R_{\mathrm{hs}}$ of all heat sinks at $U = \SI{3.7}{\metre\per\second}$ versus (a) the pressure drop $\Delta p$ and (b) the wetted surface area $A_{\mathrm{w}}$, on logarithmic axes. The dashed lines in (b) are lines of constant $h_{\mathrm{eff}}$ in \si{\watt\per\square\metre\per\kelvin}.}
  \label{fig:performance}
\end{figure}

%% file: Table4_performance.tex
\begin{table}[htbp]
  \centering
  \caption{Wetted surface area $A_{\mathrm{w}}$, thermal resistance $R_{\mathrm{hs}}$, pressure drop $\Delta p$, and effective heat transfer coefficient $h_{\mathrm{eff}}$ of all heat sinks on the fine meshes at $U = \SI{3.7}{\metre\per\second}$.}
  \label{tab:performance}
  \footnotesize
  \setlength{\tabcolsep}{0pt}
  \begin{tabular*}{\columnwidth}{@{\extracolsep{\fill}} l cccc}
    \toprule
    Design & $A_{\mathrm{w}}$ (\si{\square\mm}) & $R_{\mathrm{hs}}$ (\si{\kelvin\per\watt}) & $\Delta p$ (\si{\pascal}) & $h_{\mathrm{eff}}$ (\si{\watt\per\square\metre\per\kelvin}) \\
    \midrule
    RF-4 & 14511 & 1.48 & 9.3 & 47 \\
    RF-5 & 17247 & 1.30 & 9.8 & 45 \\
    RF-6 & 19983 & 1.16 & 10.4 & 43 \\
    RF-7 & 22719 & 1.04 & 11.2 & 42 \\
    \addlinespace
    PF-4 & 14607 & 1.09 & 30.2 & 63 \\
    PF-5 & 17632 & 0.94 & 31.1 & 60 \\
    PF-6 & 20651 & 0.84 & 34.5 & 58 \\
    PF-7 & 23670 & 0.76 & 38.4 & 56 \\
    \addlinespace
    TO-2D & 18345 & 1.21 & 10.9 & 45 \\
    TO-2DR & 21220 & 1.02 & 11.9 & 46 \\
    TO-2DC & 7776 & 2.55 & 9.9 & 51 \\
    \addlinespace
    TO-3D & 16214 & 0.85 & 46.2 & 73 \\
    TO-3DR & 20176 & 0.87 & 28.1 & 57 \\
    TO-3DC & 10265 & 1.79 & 19.6 & 54 \\
    \bottomrule
  \end{tabular*}
\end{table}

%% file: Fig8_velocity.tex
\begin{figure}[!t]
  \centering
  \pgfplotsset{velaxis/.style={width=0.86\linewidth, axis equal image, scale only axis,
      xmin=75, xmax=195, ymin=0, ymax=50, enlargelimits=false, axis on top,
      xtick={80,100,...,180}, ytick={0,20,40}, minor tick num=1,
      tick label style={font=\scriptsize}, label style={font=\footnotesize},
      tick align=inside, tick style={black, thin}, ylabel={$y$ (\si{\mm})}}}
  \begin{subfigure}[b]{\linewidth}
    \centering
    \begin{tikzpicture}
      \begin{axis}[velaxis, xticklabels={},
          colormap/viridis, point meta min=0, point meta max=11,
          colorbar horizontal, colorbar style={at={(0.5,1.06)}, anchor=south, width=0.6*\pgfkeysvalueof{/pgfplots/parent axis width},
            height=0.12cm, xtick={0,2,...,10}, tick label style={font=\scriptsize}, xticklabel pos=upper, tick align=inside,
            after end axis/.code={\node[anchor=west, font=\footnotesize, inner sep=2pt] at (rel axis cs:1,0.5) {$u$ (\si{\metre\per\second})};}}]
        \addplot graphics[xmin=75, xmax=195, ymin=0, ymax=50] {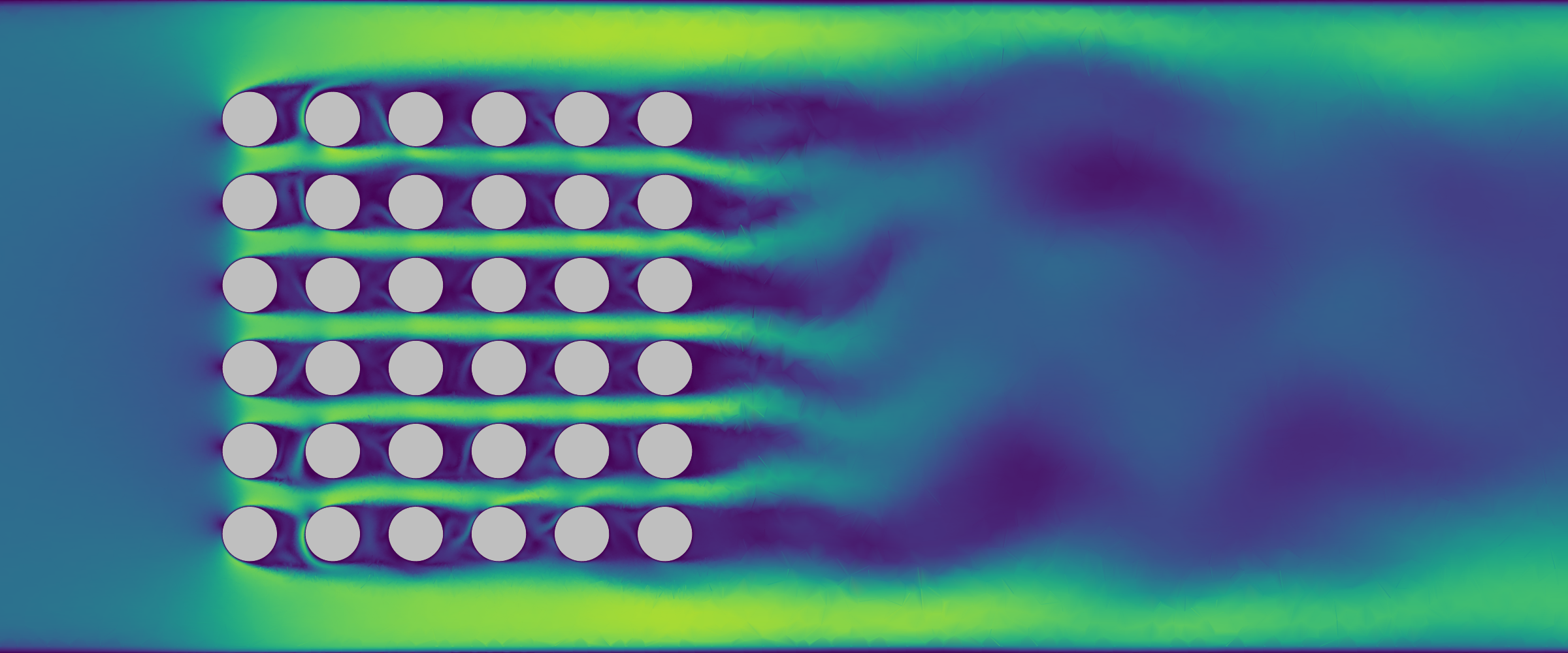};
      \end{axis}
    \end{tikzpicture}
    \caption{PF-6}
    \label{fig:velocity-pf6}
  \end{subfigure}\\[2pt]
  \begin{subfigure}[b]{\linewidth}
    \centering
    \begin{tikzpicture}
      \begin{axis}[velaxis, xticklabels={}]
        \addplot graphics[xmin=75, xmax=195, ymin=0, ymax=50] {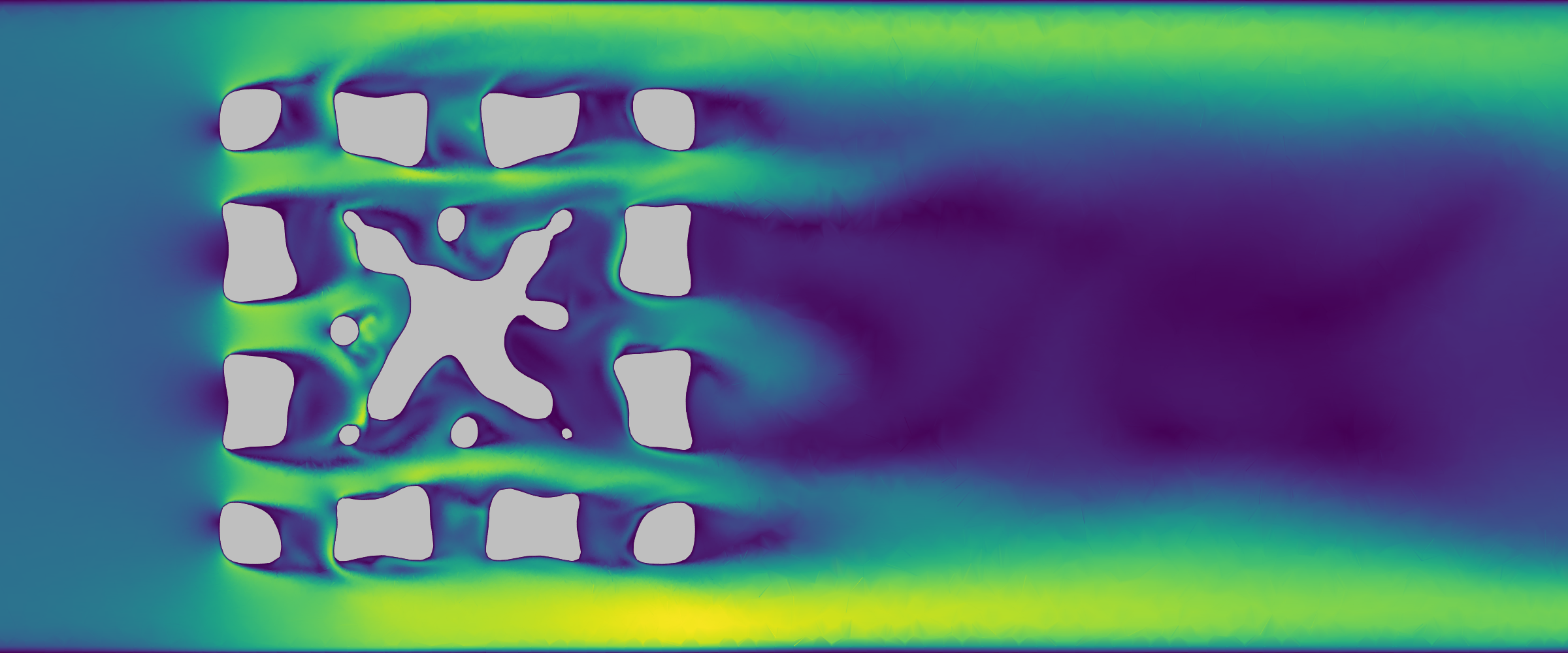};
      \end{axis}
    \end{tikzpicture}
    \caption{TO-3D}
    \label{fig:velocity-to3d}
  \end{subfigure}\\[2pt]
  \begin{subfigure}[b]{\linewidth}
    \centering
    \begin{tikzpicture}
      \begin{axis}[velaxis, xlabel={$x$ (\si{\mm})}]
        \addplot graphics[xmin=75, xmax=195, ymin=0, ymax=50] {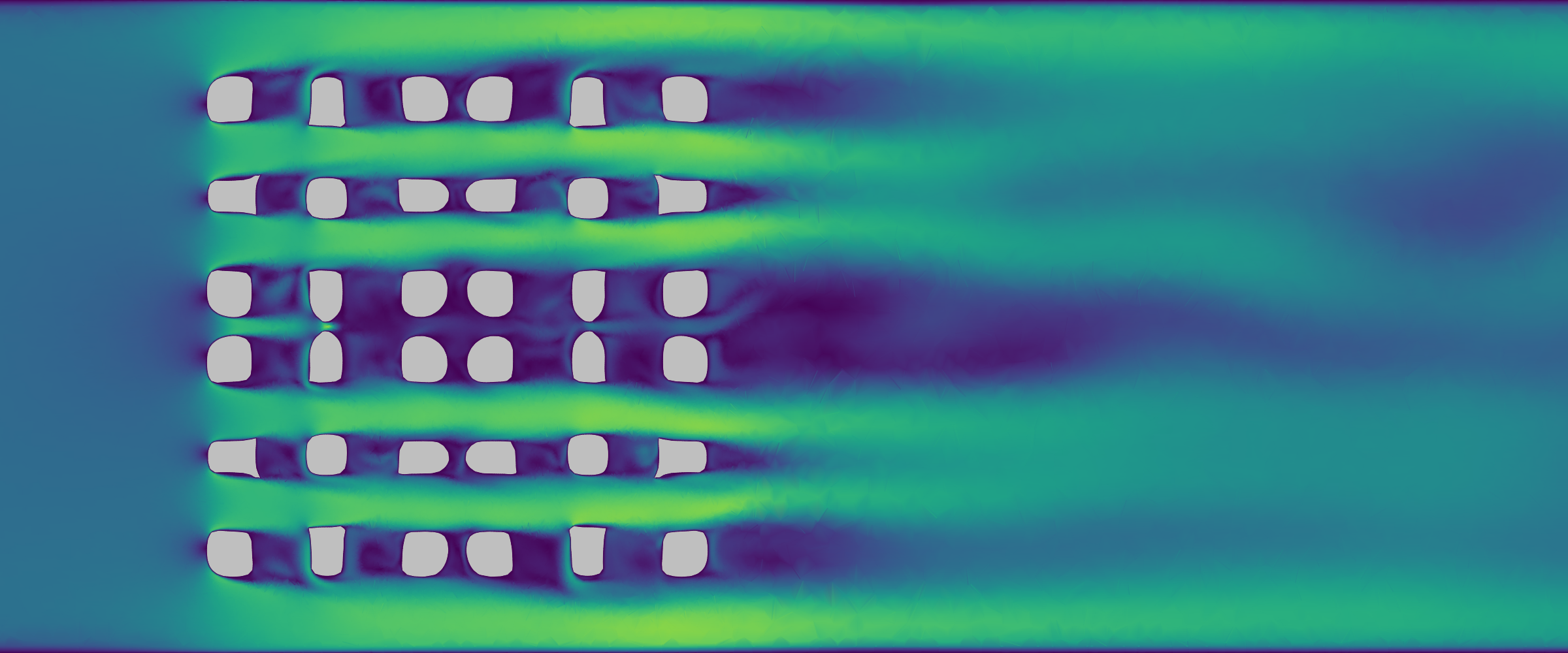};
      \end{axis}
    \end{tikzpicture}
    \caption{TO-3DR}
    \label{fig:velocity-to3dr}
  \end{subfigure}
  \caption{Velocity magnitude $u$ in the horizontal plane $z = \SI{20}{\mm}$ at $U = \SI{3.7}{\metre\per\second}$.}
  \label{fig:velocity}
\end{figure}

%% file: Fig9_validation.tex
\begin{figure}[htbp]
  \centering
  \begin{tikzpicture}
    \begin{axis}[width=0.86\linewidth, height=0.62\linewidth, scale only axis,
        xmin=-0.6, xmax=7.6, ymin=0.6, ymax=2.8,
        xtick={0,...,7}, xticklabels={RF-7,TO-2D,TO-2DR,TO-2DC,PF-7,TO-3D,TO-3DR,TO-3DC},
        xticklabel style={rotate=45, anchor=north east, inner sep=1pt, font=\scriptsize},
        ytick={0.8,1.2,...,2.8}, yticklabel style={/pgf/number format/fixed, /pgf/number format/precision=1, font=\scriptsize},
        ylabel={$R_{\mathrm{hs}}$ (\si{\kelvin\per\watt})}, label style={font=\footnotesize},
        ymajorgrids, major grid style={very thin,black!12}, tick align=inside, xtick style={draw=none},
        legend columns=3, legend cell align=left,
        legend style={font=\scriptsize, draw=none, fill=none, at={(0.5,1.02)}, anchor=south, column sep=4pt},
        error bars/error bar style={line width=0.5pt}, error bars/error mark options={rotate=90, mark size=1.5pt, line width=0.5pt}]
      \addplot[only marks, mark=square*, mark size=1.8pt, faublau, error bars/.cd, y dir=both, y explicit]
        table[x expr=\thisrow{i}-0.22, y=sim, y error=sim_err] {Fig9_validation.dat};
      \addlegendentry{CHT ($U = \SI{3.7}{\metre\per\second}$)}
      \addplot[only marks, mark=*, mark size=1.9pt, mark options={fill=schwarz037, draw=schwarz062, line width=0.5pt}, schwarz062, error bars/.cd, y dir=both, y explicit]
        table[x=i, y=exp, y error=exp_err] {Fig9_validation.dat};
      \addlegendentry{Experiment}
      \addplot[only marks, mark=diamond*, mark size=2.3pt, rwrot]
        table[x expr=\thisrow{i}+0.22, y=simU] {Fig9_validation.dat};
      \addlegendentry{CHT (measured $U$)}
    \end{axis}
  \end{tikzpicture}
  \caption{Measured and simulated thermal resistance of the eight cast heat sinks. The error bars show the grid convergence index $\mathrm{GCI}_{\mathrm{fine}}$ of the simulations and the measurement uncertainty $u_R$ of the experiments.}
  \label{fig:validation}
\end{figure}
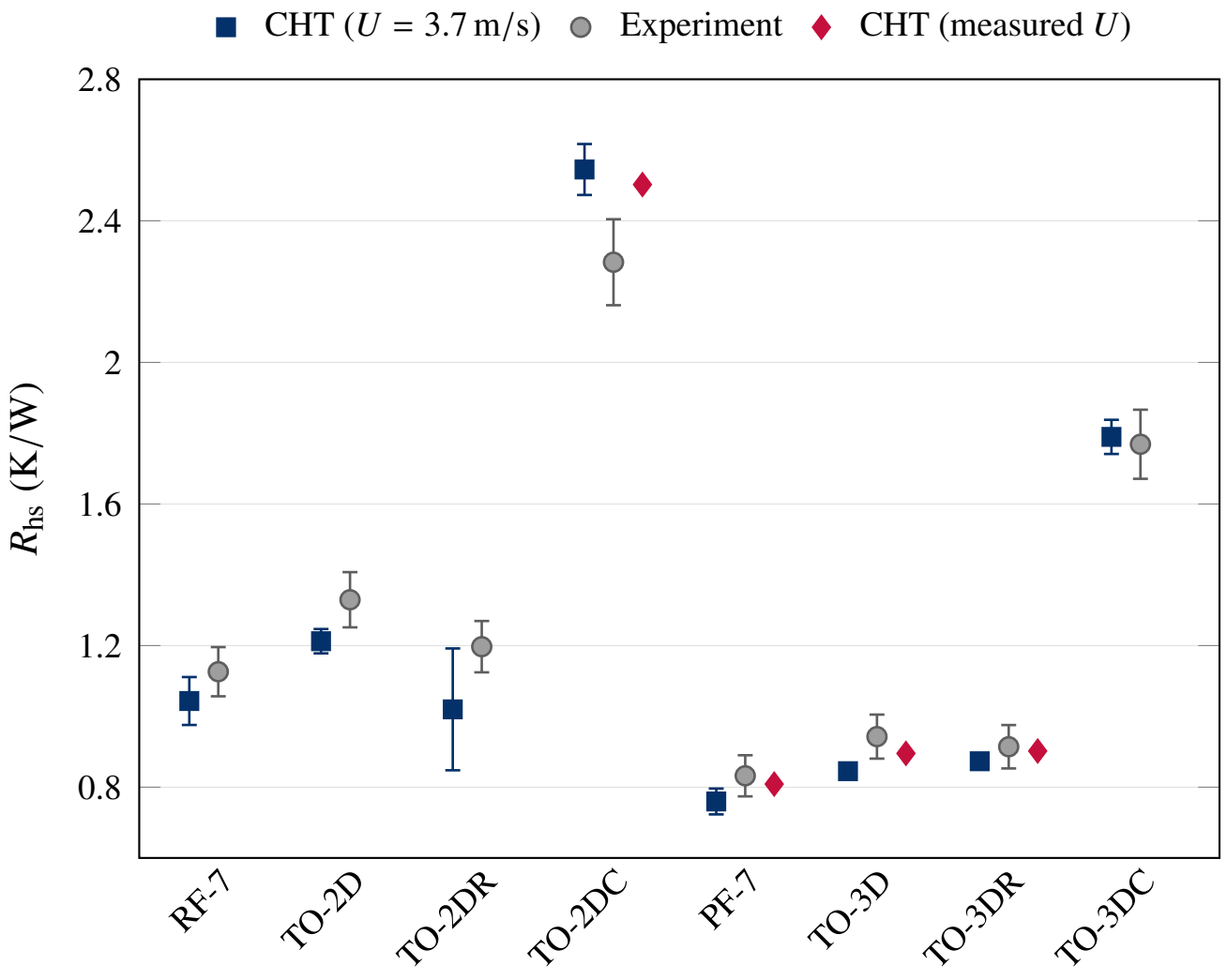

%% file: FigA1_convergence.tex
\begin{figure}[!t]
  \centering
  \pgfplotsset{
    resaxis/.style={width=0.80\linewidth, height=0.42\linewidth, scale only axis,
      xmin=0, xmax=3000, xtick={0,500,...,3000}, scaled x ticks=false,
      xticklabel style={/pgf/number format/set thousands separator={}},
      ymin=1e-8, ymax=2, ytick={1e-8,1e-6,1e-4,1e-2,1},
      ylabel={Residual},
      tick label style={font=\scriptsize}, label style={font=\footnotesize},
      grid=major, major grid style={very thin,black!15}, tick align=inside,
      every axis plot/.append style={line width=0.6pt}},
  }
  \def\resplots#1#2{%
    \addplot[faublau]                table[x=it,y=Ux]{#1};    #2{$U_x$}
    \addplot[faublau,dashed]         table[x=it,y=Uy]{#1};    #2{$U_y$}
    \addplot[faublau,densely dotted] table[x=it,y=Uz]{#1};    #2{$U_z$}
    \addplot[philorange]             table[x=it,y=p]{#1};     #2{$p$}
    \addplot[medblau]                table[x=it,y=h]{#1};     #2{Energy (fluid)}
    \addplot[rwrot]                  table[x=it,y=k]{#1};     #2{$k$}
    \addplot[natgrün]                table[x=it,y=omega]{#1}; #2{$\omega$}
    \addplot[black]                  table[x=it,y=e]{#1};     #2{Energy (solid)}
  }
  \def\nolegend#1{}
  \begin{subfigure}[b]{\linewidth}
    \centering
    \begin{tikzpicture}[trim axis left, trim axis right]
      \begin{semilogyaxis}[resaxis, xticklabels={},
          legend columns=4, legend cell align=left,
          legend style={font=\scriptsize, draw=none, fill=none, at={(0.5,1.03)}, anchor=south, column sep=4pt}]
        \resplots{FigA1_residuals_PF-7.dat}{\addlegendentry}
      \end{semilogyaxis}
    \end{tikzpicture}
    \caption{PF-7}
    \label{fig:residuals-pf7}
  \end{subfigure}\\[2pt]
  \begin{subfigure}[b]{\linewidth}
    \centering
    \begin{tikzpicture}[trim axis left, trim axis right]
      \begin{semilogyaxis}[resaxis, xlabel={Iteration}]
        \resplots{FigA1_residuals_RF-4.dat}{\nolegend}
      \end{semilogyaxis}
    \end{tikzpicture}
    \caption{RF-4}
    \label{fig:residuals-rf4}
  \end{subfigure}
  \caption{Residuals of the momentum ($U_x$, $U_y$, $U_z$), pressure ($p$), energy, $k$, and $\omega$ equations on the fine meshes: (a) PF-7, stopped after the maximum of 3000 iterations, and (b) RF-4, which reached the convergence criterion.}
  \label{fig:residuals}
\end{figure}
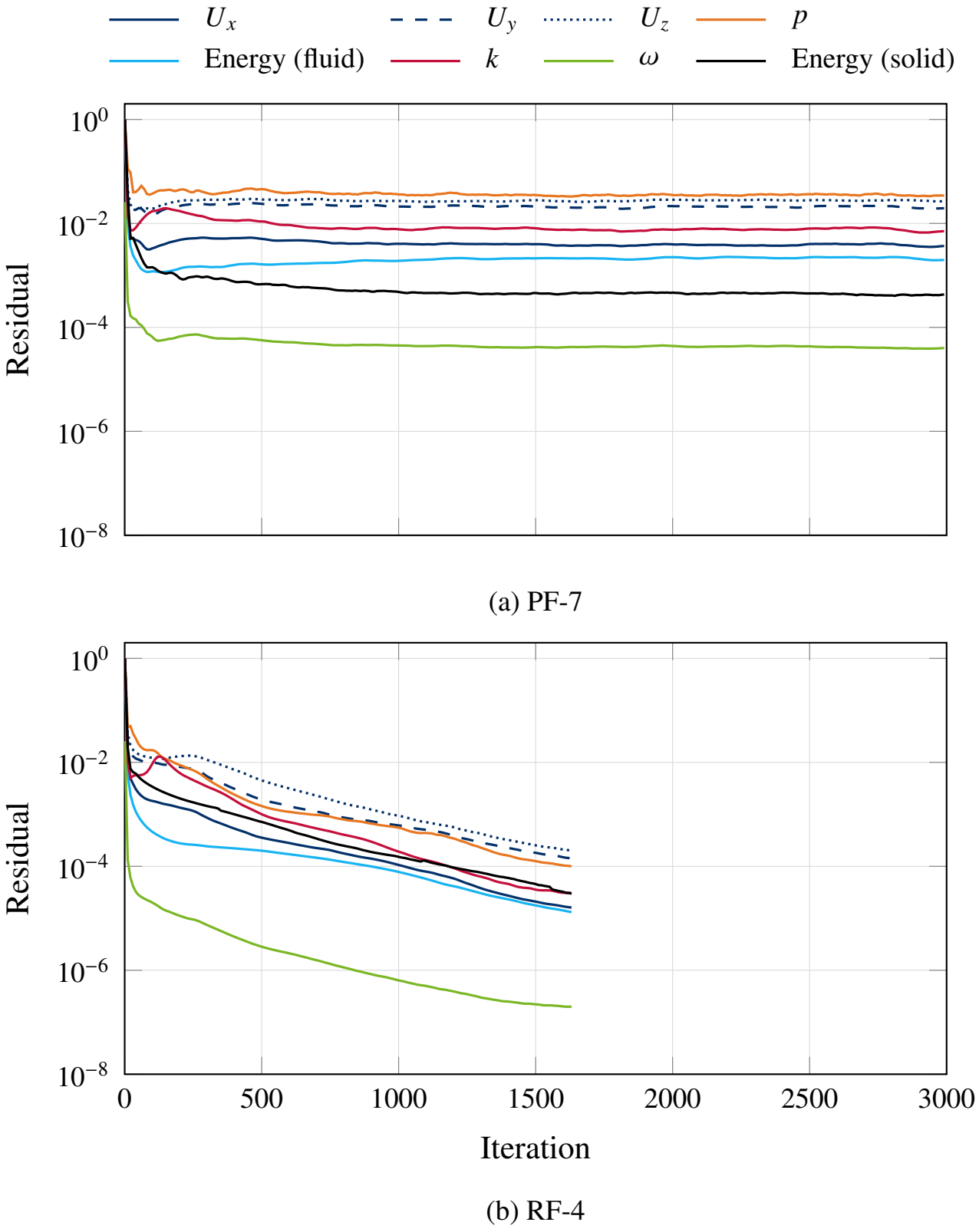